\documentclass[11pt,letterpaper]{article}
\usepackage[T1]{fontenc}
\usepackage{lmodern}
\usepackage[margin=1in]{geometry}
\usepackage{amsmath,amssymb,amsthm,mathtools}
\usepackage{microtype}
\usepackage{enumitem}
\usepackage{xcolor}
\usepackage{tikz}
\definecolor{rankblue}{HTML}{174E77}
\definecolor{rankteal}{HTML}{11766F}
\usepackage[numbers,sort&compress]{natbib}
\usepackage[colorlinks=true,linkcolor=blue!45!black,citecolor=blue!45!black,urlcolor=blue!45!black]{hyperref}
\usepackage[capitalise,noabbrev,nameinlink]{cleveref}
\newtheorem{theorem}{Theorem}[section]
\newtheorem{lemma}[theorem]{Lemma}
\newtheorem{proposition}[theorem]{Proposition}

\theoremstyle{definition}
\newtheorem{definition}[theorem]{Definition}

\newtheorem{example}[theorem]{Example}
\newcommand{\R}{\mathbb R}
\newcommand{\C}{\mathbb C}
\newcommand{\Q}{\mathbb Q}
\newcommand{\Z}{\mathbb Z}

\newcommand{\cG}{\mathcal G}

\DeclareMathOperator{\rank}{rank}
\DeclareMathOperator{\conv}{conv}
\DeclareMathOperator{\Span}{span}
\DeclareMathOperator{\diag}{diag}
\DeclareMathOperator{\tr}{tr}
\DeclareMathOperator{\vol}{vol}
\DeclareMathOperator{\ord}{ord}

\DeclareMathOperator{\poly}{poly}

\newcommand{\eps}{\varepsilon}

\newcommand{\abs}[1]{\lvert #1\rvert}

\setlist{itemsep=2pt,topsep=4pt}
\numberwithin{equation}{section}
\hypersetup{pdftitle={Integer Programming in Deterministic Singly Exponential Time},pdfauthor={Jason Luo}}
\title{Integer Programming in Deterministic Singly Exponential Time}
\author{Jason Luo\\
  {\small MIT}\\
  {\small\texttt{luojason@mit.edu}}}
\date{}
\makeatletter
\renewcommand{\@maketitle}{\newpage\null\vskip 1em
  \begin{center}
    {\LARGE\@title\par}
    \vskip 1.5em
    {\normalsize\lineskip .5em
      \begin{tabular}[t]{c}\@author\end{tabular}\par}
  \end{center}\vskip 1em}
\makeatother
\begin{document}
\hypersetup{pageanchor=false}
\pagenumbering{gobble}
\maketitle
\begin{abstract}
We give a deterministic algorithm that solves mixed-integer linear
programs in $2^{O(n)}\poly(L)$ bit operations, where $n$ is the number of
integer variables and $L$ is the input length in bits. The dependence on
$n$ is optimal up to a constant factor in the exponent unless
$\mathrm{FPT}=\mathrm{W[P]}$.

Our algorithm searches for an integer point by branching on the values
of linear combinations of the integer variables. The key idea is to use
polynomial interpolation both to choose these linear combinations and
to bound the total size of the search tree by $2^{O(n)}$.
\end{abstract}

\setcounter{tocdepth}{1}
\begingroup
\small
\tableofcontents
\endgroup
\clearpage
\pagenumbering{arabic}
\hypersetup{pageanchor=true}

\section{Introduction}\label{sec:introduction}

In mixed-integer linear programming, we optimize a linear objective
subject to linear inequalities and require some of the variables to
be integers. Lenstra~\cite{Lenstra83} showed that for any fixed number
\(n\) of integer variables, feasibility can be decided in time polynomial
in the input length \(L\). A longstanding question is whether the
dependence on \(n\) can be reduced to \(2^{O(n)}\)~\cite[Chapter~7]{DadushThesis}.

For mixed-integer linear programming, Kannan~\cite[p.~434]{Kannan} achieved a running time of
\(n^{O(n)}\poly(L)\), which Dadush~\cite[Theorem~7.1.2]{DadushThesis}
improved to \(O(n)^n\poly(L)\).

In a breakthrough work, Reis and Rothvoss~\cite[Theorems~3 and~5, Corollary~6]{RR} proved a variant of
Dadush's subspace flatness conjecture and used it to give a randomized
algorithm that reduced the dependence on \(n\) from \(2^{O(n\log n)}\)
to \(2^{O(n\log\log n)}\). Letwin, Reis, and Rothvoss~\cite[Corollary~1.3]{LRR26a}
subsequently improved the upper bound on the subspace flatness constant
to \(O(\log^{3/2} n)\). More recently, Augustino and
Chakrabarti~\cite[Corollary~1.2]{AC} improved the running time for pure
integer programming to \(2^{O(n)}(\log n)^{2n}\poly(L)\) with a
randomized algorithm.

We give a deterministic algorithm with running time
\(2^{O(n)}\poly(L)\) for mixed-integer linear programming. As in
earlier algorithms, we branch on linear combinations of the integer
variables. In each branch we fix the values of these combinations
and recurse on a problem with fewer integer variables. The main idea is to use
polynomial interpolation to choose which combinations to branch on
and to bound the size of the entire search tree.

\begin{theorem}\label{thm:main}
Given \(A\in\Q^{m\times n}\), \(B\in\Q^{m\times p}\), and \(c\in\Q^m\),
consider the system
\[
 Ax+By\le c,\qquad x\in\Z^n,\quad y\in\R^p.
\]
A deterministic algorithm finds a solution with \(y\in\Q^p\) or reports
infeasibility in \(2^{O(n)}\poly(L)\) bit operations, where \(L\) is the
total input length in bits. Given also \(w\in\Q^n\) and \(d\in\Q^p\), the
algorithm maximizes \(w^\top x+d^\top y\) in the same time,
returning an optimal solution with \(y\in\Q^p\) or reporting
infeasibility or unboundedness.
\end{theorem}

If \(\mathrm{FPT}\ne\mathrm{W[P]}\), the dependence on \(n\) in
\Cref{thm:main} is optimal up to a constant factor in the exponent.
Under this assumption, Flum and Grohe~\cite[Corollary~4.7]{FG}
rule out a deterministic algorithm for Circuit-SAT running in
\(2^{o(n)}\poly(L)\) time on circuits of size \(L\) with \(n\)
input bits.\footnote{We write \(h(n)=o(n)\) here if
there is a computable function \(b\) such that \(h(n)\le n/r\) for
every integer \(r\ge1\) and all \(n\ge b(r)\).}
The same lower bound holds for mixed-integer linear programming,
since we can reduce Circuit-SAT to it in polynomial time using
only one integer variable per input bit.
If \(\mathrm{FPT}\ne\mathrm{W[1]}\), the dependence on \(n\) is optimal
even for binary integer programming, by the analogous reduction
from CNF-SAT~\cite[Proposition~A.1]{KPSXZ}.

In Appendix~\ref{app:oracle} we extend the algorithm to compact convex
sets in \(\R^n\) given by a strong separation oracle. We can find
an integer point or certify that none exists using \(2^{O(n)}\poly(L)\)
arithmetic operations and oracle calls under the assumptions
of \Cref{thm:oracle}.

\paragraph{Concurrent work.}
While editing this manuscript, we were informed that Letwin, Reis,
and Rothvoss~\cite{LRR26} had independently and concurrently obtained
two randomized algorithms for integer programming that run in singly
exponential time. Given the potential overlap and the significance of
the result, we have decided to share the manuscript with the community
as quickly as possible and plan to revise it in the coming weeks.
After seeing their results, we continued to revise the manuscript,
including changes to the presentation and the addition of
Appendix~\ref{app:oracle}.

\clearpage
\section{Technical Overview}\label{sec:overview}

We focus on finding a feasible solution, since binary search on the
objective value reduces optimization to feasibility. Given
\(x\in\Z^n\), we can decide in polynomial time by linear programming
whether some \(y\in\R^p\) satisfies \(Ax+By\le c\). The difficulty
is finding an \(x\) for which this test succeeds. Even with few
integer variables, there may be too many choices of \(x\) to test
them all.

A linear combination of the integer variables can take far fewer
values than any of them individually. We therefore branch on the
possible values of such combinations and solve the smaller
problems recursively. Earlier algorithms control the size
of the search tree by limiting the number of branches at each step.
We use polynomial interpolation to bound the size of the entire tree,
allowing many branches at one step when the subproblems require
little further branching.

To ensure that each linear combination we branch on takes only
finitely many integer values, we first restrict \(x\) and \(y\) to
a box. By Lenstra~\cite[Section~5]{Lenstra83}, we can compute such
a box in polynomial time without changing whether the problem is feasible.
Dropping the integrality constraints on \(x\) gives the linear
programming (LP) relaxation. Since we have bounded all the variables,
the feasible region of the relaxation is a polytope. Its projection
onto the \(x\)-coordinates consists of all \(x\) for which some
\(y\) satisfies the constraints. We seek an integer point in this
projection.

The number of subproblems depends on which linear combination we
branch on. For example, suppose \(x_1\) and \(x_2\) both range over long intervals
even though \(0\le x_1+x_2\le1\). Trying each integer value of
either variable creates many subproblems, but branching on
\(x_1+x_2\) leaves just two subproblems, one with \(x_2=-x_1\)
and the other with \(x_2=1-x_1\). Both subproblems have one fewer
integer variable than the original problem.

These two subproblems are the children of the root in the search
tree. More generally, suppose there are \(d\le n\) integer
variables left and we seek an integer point in a polytope
\(P\subseteq\R^d\). We can branch on \(r\) linear combinations
at once. Write them as \(Yx\), where the rows
of \(Y\in\Z^{r\times d}\) are the \(r\) linearly independent
branching directions. One way to branch is to create a child
for each integer point \(z\) in \(YP=\{Yx:x\in P\}\) by adding
the equations \(Yx=z\).
Every integer point of \(P\) lies in one of these branches, each of
dimension at most \(d-r\).

In algorithms going back to Lenstra~\cite{Lenstra83} and
Kannan~\cite{Kannan}, the aim is to keep the number of branches
small relative to the decrease in dimension. Following
Dadush~\cite[Chapter~7]{DadushThesis}, Reis and Rothvoss~\cite[Section~6]{RR}
use subspace flatness to choose branching directions, as do
Augustino and Chakrabarti~\cite[Section~1.2]{AC}.
Reis and Rothvoss need to
consider at most \((\log n)^{O(r)}\) values of \(Yx\).
Each branch reduces the dimension by at least \(r\), so the values
of \(r\) along any path sum to at most \(n\). Multiplying the bounds
on the number of branches along a path yields at most
\((\log n)^{O(n)}\) leaves.

If we could reduce the number of branches at each step from
\((\log n)^{O(r)}\) to \(2^{O(r)}\), multiplying along a path
would yield at most \(2^{O(n)}\) leaves.
But the number of branches alone tells us little about how much
further branching each subproblem requires. For example, a node
may have many children even though all but one are themselves leaves.

Instead, we assign each node a budget to bound the total number
of its descendants. We start with \(2^{O(n)}\) at the root.
Whenever we branch, the node's budget must cover the budgets
we pass to the children plus at least a constant amount for each child.
Since every node except the root is counted once as a child,
the tree then has \(2^{O(n)}\) nodes.

\subsection{Bounding the search tree by interpolation}\label{sec:idea}

To see how to divide the budget of a node among its children,
suppose for now that we have a finite nonempty set
\(A\subseteq\Z^d\) of candidates for \(x\). Each child considers
only the points of \(A\) on its branch. In \Cref{sec:overview-algorithm}
we use interpolation to choose a projection \(Y\) and then apply
the argument below to candidates for \(Yx\) in place of \(x\).
\Cref{sec:overview-state} explains how to change the candidates
between recursive calls.

Since the branches partition \(A\), we could divide \(|A|\)
among the children by counting the points on each branch.
The difficulty is that \(|A|\) can be arbitrarily large even for
fixed \(n\), so counting points does not give us a budget of
\(2^{O(n)}\) at the root.

The idea is to express \(|A|\) as a dimension and then reduce
that dimension by restricting the degree of the polynomials
we use. To interpolate on \(A\) is to find a polynomial taking
prescribed values at the points of \(A\). With no restriction on
the degree, we can prescribe these values independently, since
for each point there is a polynomial that is one there and zero
at every other point. Thus the space of evaluations
\((f(a))_{a\in A}\) of all polynomials \(f\) has dimension \(|A|\).

Restricting the degree lets us start with a budget of \(2^{O(n)}\):
in \(d\le n\) variables there are only \(\binom{d+k}{d}=2^{O(n)}\)
monomials of degree at most \(k\) when \(k=O(n)\). Thus the space
of evaluations of these polynomials on \(A\) has dimension at most
\(2^{O(n)}\), regardless of how many points \(A\) contains.

But the dimensions of the spaces of evaluations on the branches
can add up to more than the dimension on \(A\), so we cannot use
this dimension as our budget.
For instance, the constant polynomials span a one-dimensional space,
but we can choose a different constant on each branch. For the
dimensions after branching to sum to no more than the dimension
before branching, we need a single polynomial of degree at most
\(k\) that agrees on each branch with the polynomial chosen for
that branch.

Recall our example of branching on \(\ell(x)=x_1+x_2\). If we
choose \(f_0\) on \(\ell=0\) and \(f_1\) on \(\ell=1\), then
\[
                         (1-\ell)f_0+\ell f_1
\]
interpolates these choices, since it equals \(f_0\) where \(\ell=0\)
and \(f_1\) where \(\ell=1\). But even
when \(f_0\) and \(f_1\) have degree at most \(k\), the interpolating
polynomial can have degree \(k+1\).

\paragraph{Interpolation with weighted degree.}
The extra degree comes from multiplying by \(\ell\) and \(1-\ell\).
We therefore modify the degree so that multiplying by the linear
function we branch on costs nothing.

We assign a \emph{price} \(v_i\in[0,1]\) to each member of a
basis \(\ell_1,\ldots,\ell_d\) of the linear functions on \(\R^d\).
In place of the degree of a product we use a weighted version
of degree called its \emph{cost}, the sum of the prices of its
factors. A polynomial has cost at most
\(c\) if it is a linear combination of products of cost at most
\(c\). At the root all prices are one, so cost agrees with degree.

A linear function \(\ell\) has price at most \(q\) if it is a linear
combination of the \(\ell_i\) with \(v_i\le q\). We call \(\ell\)
\emph{free} if its price is zero. Multiplying by a free
\(\ell\) preserves any limit on cost, as does multiplying by
\(1-\ell\), since \((1-\ell)f=f-\ell f\).

For more than two branches, we use Lagrange interpolation.
For each branch, we multiply the polynomial chosen on that branch
by a polynomial in \(\ell\) that equals one there and zero on all
the other branches. Adding the products then interpolates our
choices. If \(\ell\) is free, every power of \(\ell\) costs
nothing, so the sum satisfies the same cost limit.

If we branch on several free linear functions at once, we use
one such factor for each function. Their product equals one on
the chosen branch and zero on every other branch.

Thus we can choose polynomials of cost at most \(c\) independently
on the branches and interpolate their values on \(A\) with a
single polynomial of cost at most \(c\). Conversely, the values on the
branches determine all the values on \(A\). Thus at each cost limit
\(c\), the dimensions of the spaces of evaluations on the branches
sum to the dimension of the space of evaluations on \(A\).

\paragraph{Choosing the prices.}
Making \(\ell\) free lets us branch on its values, but it can
also increase the dimension of the space of polynomial evaluations
on \(A\). For example, if \(\ell\) takes a different value at each
point of \(A\), we can interpolate arbitrary values on \(A\) at
no cost using only polynomials in \(\ell\). The dimension would
then equal \(|A|\), and we would be back to counting points.

We would like to make \(\ell\) free when it takes few distinct
values on \(A\), while keeping the sum of the dimensions on the
branches small. Since this sum equals the dimension of the space
of evaluations on \(A\), a natural approach is to choose prices
that minimize this dimension. But at a fixed cost limit, raising
a price never increases the dimension, so setting all prices to
one would always be optimal.

We therefore choose a cutoff \(S\) on the cost of the polynomials
that depends on the prices.
Lowering a price reduces the cost of some polynomials, but it
also lowers \(S\). If the lower value of \(S\) excludes enough
other polynomials, the dimension of the space of polynomial
evaluations on \(A\) decreases.

\paragraph{Dividing the budget among the children.}
When we branch, we want to set aside a constant amount of the
node's budget for each child and divide the rest among the children.
One way to do this would be to lower the cutoff \(S\) on each
branch. But lowering the cutoff need not decrease the dimension
of the space of evaluations. For example, on four distinct points of the line, \(1,x,x^2,x^3\)
already let us prescribe arbitrary values. If the price of \(x\)
is one, lowering \(S\) from five to four leaves all four powers
available.

\begin{figure}[!ht]
\centering
\begin{tikzpicture}[x=.89cm,y=.48cm,font=\small]
\foreach \a/\b/\c in {0/1/1,1/2/2,2/3/3,3/5/4}{
  \fill[rankblue!13] (\a,0) rectangle (\b,\c);
}
\foreach \y/\x in {1/1,2/2,3/3} {
 \draw[white,thick] (\x,\y)--(5,\y);
}
\draw[rankblue,very thick] (0,1)-|(1,2)-|(2,3)-|(3,4)--(5,4);
\draw[rankblue,densely dashed] (5,0)--(5,4.55);
\node[above] at (2.5,4.55) {\(v=1,\quad S=5\)};
\node[rankblue] at (3.55,1.5) {\(\boldsymbol{F=14}\)};
\begin{scope}[xshift=6.85cm]
\fill[rankteal!15] (0,0) rectangle (1,4);
\foreach \y in {1,2,3} {\draw[white,thick](0,\y)--(1,\y);}
\draw[rankteal,very thick] (0,4)--(1,4);
\draw[rankteal,densely dashed] (1,0)--(1,4.55);
\draw[black!50,dotted,thick](1,4)--(5,4);
\node[above] at (2.5,4.55) {\(v=0,\quad S=1\)};
\node[rankteal] at (2.5,1.5) {\(\boldsymbol{F=4}\)};
\end{scope}
\foreach \shift in {0,6.85}{
 \begin{scope}[xshift=\shift cm]
  \draw[->] (0,0)--(5.35,0) node[right]{\(c\)};
  \draw[->] (0,0)--(0,4.58);
  \node[rotate=90] at (-.86,2.2) {dimension};
  \foreach \x in {0,...,5} \node[below] at (\x,0) {\footnotesize \(\x\)};
  \foreach \y in {1,...,4} \node[left] at (0,\y) {\footnotesize \(\y\)};
 \end{scope}
}
\end{tikzpicture}
\caption{The score (shaded area) for four distinct points on a line with \(S=1+3v+v^2\).
At \(v=1\) the powers \(1,x,x^2,x^3\) contribute \(5+4+3+2\).
At \(v=0\) all four cost nothing, but the cutoff falls to one.}
\label{fig:area}
\end{figure}
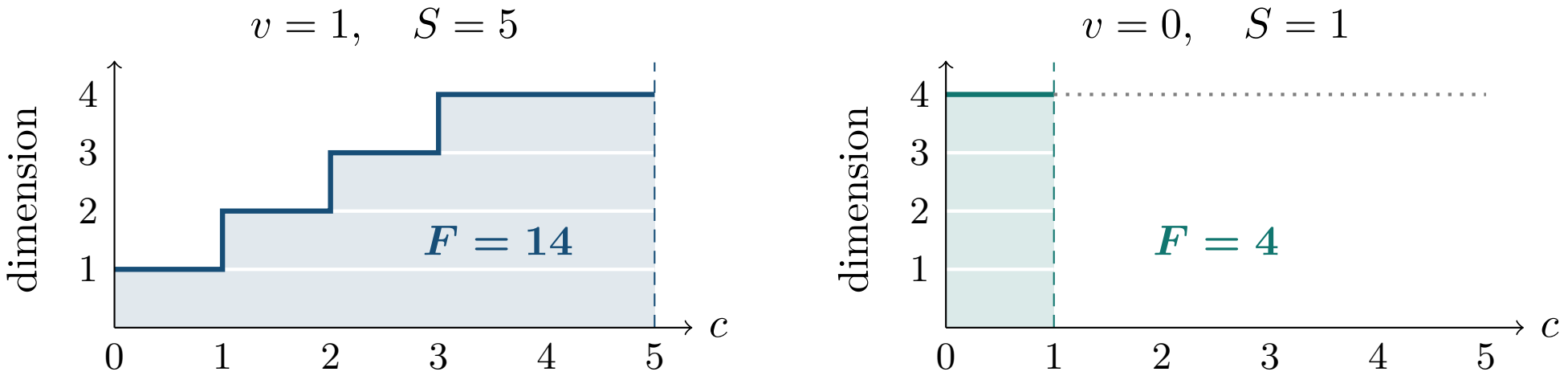

Let \(D_v(c)\) be the dimension of the space of evaluations on
\(A\) of polynomials of cost at most \(c\). We use the area under
the graph of \(D_v\) up to \(S\), which we call the \emph{score}.
In \Cref{fig:area}, lowering \(S\) from five to four reduces the
area by four. In general, lowering \(S\) by one reduces the area
by at least one, since the constant polynomial \(1\) contributes
at every cost limit. When we branch on free linear functions, the dimensions add
across the branches at every \(c\), so the scores add as well.

We choose the basis and prices to minimize the score
\[
       F(v)=\int_0^{S(v)}D_v(c)\,dc
       \qquad\text{with}\qquad S(v)=b+\sum_{i=1}^d(3v_i+v_i^2).
\]
We lower \(b\ge1\) as the number of variables decreases.
The term \(3v_i\) will let us shrink the convex hull of \(A\)
by a factor of three (\Cref{sec:intro-cover}). We use this factor
in \Cref{sec:overview-algorithm} to leave enough room to round a
fractional point to an integer point without leaving \(P\).
For a fixed basis,
the quadratic terms make the score strongly convex in the prices
(\Cref{lem:strong-convexity}), so a score close to the minimum
requires prices close to optimal.

To see how prices affect the score, form a matrix with one column
\((f(a))_{a\in A}\) for each product \(f\) of the linear functions
\(\ell_1,\ldots,\ell_d\), allowing repetitions. We consider the
columns in order of increasing cost and keep each column that
increases the dimension of the span. If its cost is \(c<S\), it
adds one to \(D_v\) from \(c\) up to \(S\) and hence \(S-c\) to the score.

For the four points in \Cref{fig:area}, making \(x\) free minimizes
the score, so we can branch on all four values of \(x\) without
increasing the sum of the scores. With twenty distinct points
and the same \(b=1\), making \(x\) free would give a score of
twenty. At a price of one, the cutoff is five and the score is
only \(5+4+3+2+1=15\). Thus the minimizing price is now positive.

\paragraph{Bounding the number of nodes.}
At each node we start with the prices inherited from the parent,
or with all prices equal to one at the root. The score at these
prices is the budget \(L_{\mathrm{parent}}\) we have to divide
among the children. For now, suppose we can minimize the score
exactly. Since we could keep the basis and prices we started
with, the minimum score is at most \(L_{\mathrm{parent}}\).

If some nonzero linear function is free at the minimum, we branch
on a basis of the free linear functions. We can choose this basis
to have integer coefficients (\Cref{lem:free-fibers}). The points
of \(A\) that agree on all free linear functions form a \emph{fiber},
and we have one branch for each fiber. By interpolation, the scores
on these branches sum to the minimum score at the same cutoff.

To set aside a constant amount of the budget for each child, we
make the cutoff decrease with the number of integer variables.
Specifically, we set \(b=3d\) when there are \(d\) integer variables.
Each branch eliminates at least one integer variable, so even if
we keep the remaining prices unchanged, the cutoff decreases by
at least three.

Recall that lowering the cutoff by one decreases the score by
at least one, since the constant polynomial \(1\) contributes
at every cost limit. We can therefore set aside one unit of the
budget for each child and use the remaining score on its branch
as its budget. Writing \(u\) for the values we branch on, we have
\[
    \sum_u \bigl(L_{\mathrm{child},u}+1\bigr)\le L_{\mathrm{parent}}.
\]
Since every node except the root is counted once as a child, the
number of nodes is at most one plus the budget at the root.

It remains to bound the budget at the root. All prices initially
equal one, so the cutoff is \(7d\le 7n\). There are at most
\(\binom{8n}{n}=2^{O(n)}\) monomials of degree below the cutoff,
each contributing at most \(7n\) to the score. Thus the entire
search tree has \(2^{O(n)}\) nodes.

\subsection{Certifying feasibility when no direction is free}\label{sec:intro-cover}

We have shown how to branch whenever some nonzero linear function
is free at the minimum. If no direction is free, we need to
certify feasibility without branching.

In Lenstra's algorithm~\cite{Lenstra83}, the flatness theorem
guarantees that if \(P\) contains no integer point, there is a
direction with few possible integer values. We need a similar
guarantee for the directions on which we can branch without
exceeding our budget.

We show that if all prices are positive at the minimum, the
points of \(A\) are spread out enough that every translate of
their convex hull contains an integer point, even after we shrink
the hull by a factor of three. In \Cref{sec:overview-algorithm}
we use this property to show that \(P\) contains an integer point.

\paragraph{Points on a line.}
Recall that the price of \(x\) at the minimum was zero for four
points and positive for twenty. To see where the change occurs,
consider \(k\) distinct integers. When \(x\) is free, the powers
\(1,x,\ldots,x^{k-1}\) let us interpolate arbitrary values.
As we increase the price of \(x\) from zero, the cutoff initially
increases three times as fast as the price of \(x\), while the
cost of \(x^j\) increases \(j\) times as fast. Each power contributes the cutoff minus its cost,
so the score initially decreases precisely when the average
degree \((k-1)/2\) exceeds three. Since the score is convex in
the price of \(x\), the minimizing price is positive precisely
when \(k\ge8\) (\Cref{ex:line}).

Eight distinct integers span an interval of length at least seven.
Even after we shrink the interval by a factor of three, every
translate contains an integer. Writing \(C=\conv(A)\), we prove that the same holds
in every dimension. If all prices are positive at the minimum,
every translate of \(C/3\) contains an integer point
(\Cref{thm:covering}).

\paragraph{Keeping some linear combinations fixed.}
A fractional point may already have integer values for some of
the linear combinations we are interested in. We would like to
round the point to an integer point without changing these values.
For example, if \(x_1+x_2=1\), we can change \(x_1\) only if
we change \(x_2\) by the opposite amount.

In our application, the linear combinations we want to keep fixed
are the free linear functions. We can therefore move only in
their common kernel \(U\). Since the free linear functions are
constant on each fiber, subtracting one point in the fiber from
every point in that fiber gives vectors in \(U\). Let \(D\) be
the convex hull of these differences over all fibers.
We show that every point of \(U\) differs from an integer point
in \(U\) by a vector in \(D/3\).

It suffices to prove the claim when all prices are positive at the
minimum. Indeed, subtracting a point from every point in its fiber
translates the fiber into \(U\), where all free linear functions
vanish. If the remaining prices still minimize the score, we can
apply the claim in \(U\) with \(D\) in place of \(C\).

Recall that each fiber corresponds to one branch in \Cref{sec:idea}.
There we showed that we can choose a polynomial independently on
each branch and interpolate their values with a single polynomial
without increasing the cost limit. We can therefore translate the
fibers separately. Even if two points from different fibers
coincide after translation, their evaluations occupy separate
entries in each column.
Translating a fiber adds a constant to each linear
function, so the dimension of the space of evaluations on that fiber
stays the same at every cost limit. If changing the basis and prices
in \(U\) reduced the sum of the scores on the translated fibers,
we could make the same change in the original space, keeping the
free directions, and lower the original score (\Cref{sec:positive-prices}).

\paragraph{Representing integer points by monomials.}
We can therefore assume that all prices are positive at the
minimum. We want to show that every translate \(t+C/3\) contains
an integer point.
We associate each \(a\in A\) with the monomial
\(X^a=X_1^{a_1}\cdots X_d^{a_d}\), allowing negative powers.
Polynomials that allow negative powers are called Laurent
polynomials.

\paragraph{Constructing Laurent polynomials that vanish at \(\mathbf1\).}
We use complex analysis to construct a nonzero function whose
Laurent expansion contains only monomials with exponents near
\(t+C/3\). Since these exponents are integer vectors, any nonzero
term gives us an integer point near \(t+C/3\).

How much we can shrink \(C\) depends on the
order to which our Laurent polynomials vanish at
\(\mathbf1=(1,\ldots,1)\). We want both the polynomials and
many of their derivatives to vanish there. The idea is to remove
copies of the linear functions \(\ell_i\) from the polynomials
we used for interpolation and restore them one at a time by
differentiation.

To shrink \(C\) by a factor of three, we will need to remove,
on average, three copies of each linear function \(\ell_i\) per
column. Recall that for points on a line, a positive price at
the minimum forced the average degree to exceed three. A similar
argument works in higher dimensions.

Suppose we lower the price of \(\ell_i\) by a small amount
\(\delta\) and, for simplicity, that the same columns still
determine the score. The cutoff decreases by at least \(3\delta\),
while the cost of each polynomial decreases by \(\delta\) for
every copy of \(\ell_i\) it contains. Recall that a column of
cost \(c\) contributes \(S-c\) to the score. If the polynomials
contained fewer than three copies of \(\ell_i\) on average,
lowering its price would decrease the score, contradicting
optimality.

The difficulty is that different choices of independent columns
can give the same score, and the choice that works for one
\(\ell_i\) may not work for another. By considering simultaneous
decreases in several prices, we show that we can combine lists
of columns so that the average is at least three for every
\(\ell_i\) (\Cref{lem:covering-balanced-bases}).

Suppose one of the columns we kept consists of the evaluations
of \(\ell_1^3\ell_2\). Since this column is independent of all
columns of lower cost, we can choose weights on the points of
\(A\) such that the weighted sum of evaluations vanishes for
every polynomial of lower cost but not for \(\ell_1^3\ell_2\).

Remove the three copies of \(\ell_1\) and take the same weighted
sum of \(\ell_2(a)X^a\) over \(a\in A\). The resulting Laurent
polynomial vanishes at \(\mathbf1\), since \(\ell_2\) has lower
cost than \(\ell_1^3\ell_2\).

\begingroup\postdisplaypenalty=10000\interlinepenalty=10000
The reason for representing each point \(a\) by \(X^a\) is that
\[
                   X_j\frac{\partial}{\partial X_j}X^a=a_jX^a.
\]
By taking a linear combination of these derivatives, we can
multiply each term by \(\ell_1(a)\) and thus restore one copy
of \(\ell_1\) at a time. After restoring one or two copies,
the corresponding derivative still vanishes at \(\mathbf1\),
since both \(\ell_1\ell_2\) and \(\ell_1^2\ell_2\) have lower
cost than the original polynomial. Restoring the third copy
recovers the nonzero weighted sum for \(\ell_1^3\ell_2\) at
\(\mathbf1\).\par
\endgroup

\paragraph{Why vanishing at one point is insufficient.}
Vanishing to high order at one point says little by itself about
the convex hull of the exponents. For example, consider
\[
             (X_1-1)^3(X_2-1)^3
             \qquad\text{and}\qquad
             (X_1-1)^6.
\]
Both vanish to order six at \((1,1)\). For the first polynomial
the convex hull of the exponents is the square \([0,3]^2\).
Every translate of \([0,1]^2\) contains an integer point. For the
second polynomial all exponents lie on a line, and translating
this line slightly can leave it with no integer point at all.

The second polynomial vanishes to order six along the entire
line \(X_1=1\). In our construction, restoring all the copies
of the linear functions by differentiation recovers the original
independent columns. We use
their independence to show that the Laurent polynomials cannot
all vanish to high order along the same hypersurface, even after
suitable changes of variables (\Cref{lem:covering-divisorial-bound}).

\paragraph{Why we can shrink \(C\) by a factor of three.}
In our example, we removed three copies of \(\ell_1\) but none
of \(\ell_2\). To remove enough copies of every \(\ell_i\), we
use several columns together. By \Cref{lem:covering-balanced-bases},
we can choose \(M\) columns so that across them we can remove
\(3M\) copies of each \(\ell_i\).

We multiply the corresponding Laurent polynomials so that their
orders of vanishing at \(\mathbf1\) add. Their exponents also add,
so the exponents of the product lie in \(MC\).

We use H\"ormander's theorem (\Cref{ext:hormander}) to construct
a holomorphic function that equals one at \(\mathbf1\) and whose
growth we can control using the Laurent polynomials. For this
construction we need the polynomials to vanish to high order at
\(\mathbf1\) without all vanishing to high order along the same
hypersurface.

By Liu's lemma (\Cref{ext:laurent}), controlling how fast the
function grows as the absolute values of the coordinates approach
zero or infinity restricts the exponents in its Laurent expansion.
Since we removed \(3M\) copies of each linear function, we can
shrink \(MC\) by a factor arbitrarily close to \(3M\) and
translate it by \(t\). Thus we can confine the exponents to
any prescribed neighborhood of
\[
             t+\frac{MC}{3M}=t+\frac C3.
\]
The exponent of any nonzero term is then an integer point in
the chosen neighborhood.
Since \(C\) is compact and \(\Z^d\) is discrete, \(t+C/3\)
itself contains an integer point.

\subsection{Finding the candidates and choosing the branches}\label{sec:overview-algorithm}

In \Cref{sec:idea} we chose the branches assuming we already
had a list of candidates. We cannot simply list the integer
points of \(P\). There may be too many, and finding even one
would solve the problem.

Instead, we use the integer points in \(YP\) as candidates for
the values of \(Yx\). We use interpolation twice at each node.
First, we choose \(Y\) so that we can list the candidates in
singly exponential time. We then interpolate on these candidates
to decide how to group them into branches.

We also choose \(Y\) so that whenever \(Ya\) is integral, we can
round \(a\) to a nearby integer point without changing \(Ya\).
Near the boundary of \(P\), rounding may take us outside \(P\).

\paragraph{Choosing \(Y\).}
To measure how far we can move in each direction, choose a center
\(z_0\) of \(P\) and let
\[
                       K=(P-z_0)\cap(z_0-P).
\]
Thus \(k\in K\) if both \(z_0+k\) and \(z_0-k\) belong to \(P\).
In particular, \(K\) always contains the origin, so we can start
interpolating without knowing whether \(P\) contains an integer point.

Since \(K\) is symmetric and convex, the difference of any two
points in \(K\) lies in \(2K\). If we interpolate on integer
points of \(K\), the convex hull of the differences within fibers
therefore lies in \(2K\). By \Cref{sec:intro-cover}, rounding
then moves a point by a vector in \(2K/3\).

Suppose first that we could interpolate on all the integer
points of \(K\). We would minimize the score and take as the
rows of \(Y\) a basis of the free linear functions. Two points
then lie in the same fiber precisely when they have the same
value of \(Yx\).

Setting all prices to one shows that the minimum score is at
most \(2^{O(d)}\). The scores on the fibers sum to this minimum,
and the constant polynomial \(1\) contributes at least one to
each. Thus \(Yx\) takes at most \(2^{O(d)}\) distinct values on
the integer points of \(K\).

So far we have counted only the images of integer points in \(K\).
An integer point in \(YK\) may be the image of a real point in
\(K\) without being the image of any integer point in \(K\).

We choose a basis with \(Y\Z^d=\Z^r\) (\Cref{ext:lp}), so
whenever \(Ya\) is integral, we can find an integer point \(x\)
with \(Yx=Ya\). Since \(x-a\in\ker Y\), \Cref{sec:intro-cover}
lets us move \(x\) to an integer point in \(a+2K/3\) without
changing \(Yx\).
If \(Y=0\), we can round the center \(z_0\) itself to an integer
point in \(P\).

To leave room for rounding, we first count the integer points
in \(\rho YK\) for a constant \(0<\rho\le1/3\). For each such \(z\),
we can find \(a\in\rho K\) with \(Ya=z\) by linear programming.
Since \(a+2K/3\subseteq K\), we can round \(a\) to an integer point
in \(K\) with image \(z\). Thus distinct values of \(z\) correspond
to distinct fibers.

For a suitable choice of \(z_0\), we can cover \(P\) by
\(2^{O(d)}\) translates of \(K\). Using this fact, we show that
\(YP\) contains at most \(2^{O(d)}\) times as many integer points
as \(\rho YK\) (\Cref{lem:geometry}). Hence \(YP\) contains only
\(2^{O(d)}\) candidates.

\paragraph{Finding enough points in \(K\).}
There may be too many integer points in \(K\) to list. If we
interpolate on just a subset, differences between points in the
same fiber still lie in \(2K\), so we can round without
changing \(Yx\). But the score now bounds the number of distinct
values of \(Yx\) on the subset alone. We can no longer conclude
that \(YP\) contains few integer points.

We start by interpolating at the origin alone. After choosing
\(Y\), we check whether \(\rho YK\) contains few enough integer
points that we can list all the candidates in \(YP\). Otherwise,
we use rounding to find integer points of \(K\) with distinct
values of \(Yx\). We add these points to the set on which we
interpolate and minimize the score again.

As in \Cref{sec:idea}, if all rows of \(Y\) remained free, we
would be back to counting points. Even if their prices increased
only slightly, we could still interpolate arbitrary values on the
added points at little cost. We add enough points that keeping
all these prices small would give a higher score than setting
all prices to one.

Thus the price of at least one row of \(Y\) must increase
substantially. By strong convexity, using the new prices even
on the original set of points increases the score by at least
\(2^{-O(d)}\). Adding points can only increase the dimension
of the space of evaluations at each cost limit, so the minimum
score increases by at least \(2^{-O(d)}\) per round
(\Cref{sec:first}). Since the minimum score never exceeds
\(2^{O(d)}\), at most \(2^{O(d)}\) rounds suffice.

\paragraph{Choosing the branches.}
We can afford to list \(2^{O(d)}\) candidates at a node.
But creating a child for each candidate could give us \(2^{O(d)}\)
branches even when we eliminate only one variable. Over \(n\)
levels, this would give an upper bound of \(2^{O(n^2)}\) on the
number of nodes. We therefore group candidates into branches
by interpolation as in \Cref{sec:idea}.

We first discard candidates for which \(Yx=z\) contradicts the
polynomial relations passed down by the parent
(\Cref{sec:overview-state}). If none remain, the current subproblem
is infeasible. Otherwise we minimize the score on the remaining
candidates and take as the rows of \(V\) a basis of the free
linear functions of \(z\). If \(V\ne0\), we branch on \(VYx\).
For each distinct value \(u=Vz\) we impose \(VYx=u\), eliminating
at least one integer variable.

\paragraph{Certifying feasibility when \(V=0\).}
We can now see why we wanted to shrink the convex hull by a
factor of three. The first application of interpolation lets us
round a point \(a\) with \(Ya\) integral by moving it by a vector
in \(2K/3\). To leave room for this move, we shrink \(P\) by a
factor of three about \(z_0\). When \(V=0\), the second application
of interpolation guarantees that the smaller polytope contains
such a point \(a\).

\begin{figure}[!ht]
\centering
\begin{tikzpicture}[x=1.42cm,y=1.05cm,font=\small]
  \filldraw[fill=rankblue!6,draw=rankblue,thick]
    (-3.25,-1.435)--(4.15,-.325)--(4.15,2.075)--(-3.25,.965)--cycle;
  \filldraw[fill=rankteal!18,draw=rankteal,thick]
    (-.7833,-.265)--(1.6833,.105)--(1.6833,.905)--(-.7833,.535)--cycle;
  \draw[rankblue,densely dashed] (1,-1.76)--(1,1.6025);
  \foreach \x in {-3,...,4}
    \foreach \y in {-1,0,1,2}
      \fill[black!55] (\x,\y) circle (1.2pt);
  \node[rankblue] at (-2.6,.64) {\(P\)};
  \draw[rankteal,->,>=stealth] (-1.37,-.46)--(-.62,.08);
  \node[rankteal] at (-2.1,-.53) {\((P+2z_0)/3\)};
  \draw[rankteal,very thick,->,>=stealth] (1,.32)--(1,.98);
  \fill[rankteal] (.45,.32) circle (1.6pt) node[left] {\(z_0\)};
  \fill[rankteal] (1,.32) circle (2pt) node[right] {\(a\)};
  \fill (1,1) circle (2pt) node[above right] {\(a+2k/3\)};
  \draw[rankblue,thick] (-3.25,-1.76)--(4.15,-1.76) node[right] {\(YP\)};
  \draw[rankteal,line width=2.2pt] (-.7833,-1.76)--(1.6833,-1.76);
  \foreach \x in {-3,...,4}
    \fill (\x,-1.76) circle (1.6pt) node[below] {\(\x\)};
\end{tikzpicture}
\caption{For \(Yx=x_1\), the projection \(YP\) contains eight integers.
The highlighted interval is the projection of \((P+2z_0)/3\).
It contains \(1\), so we can choose a point \(a\) whose first
coordinate is \(1\) and move vertically to an integer point in \(P\).}
\label{fig:cover}
\end{figure}
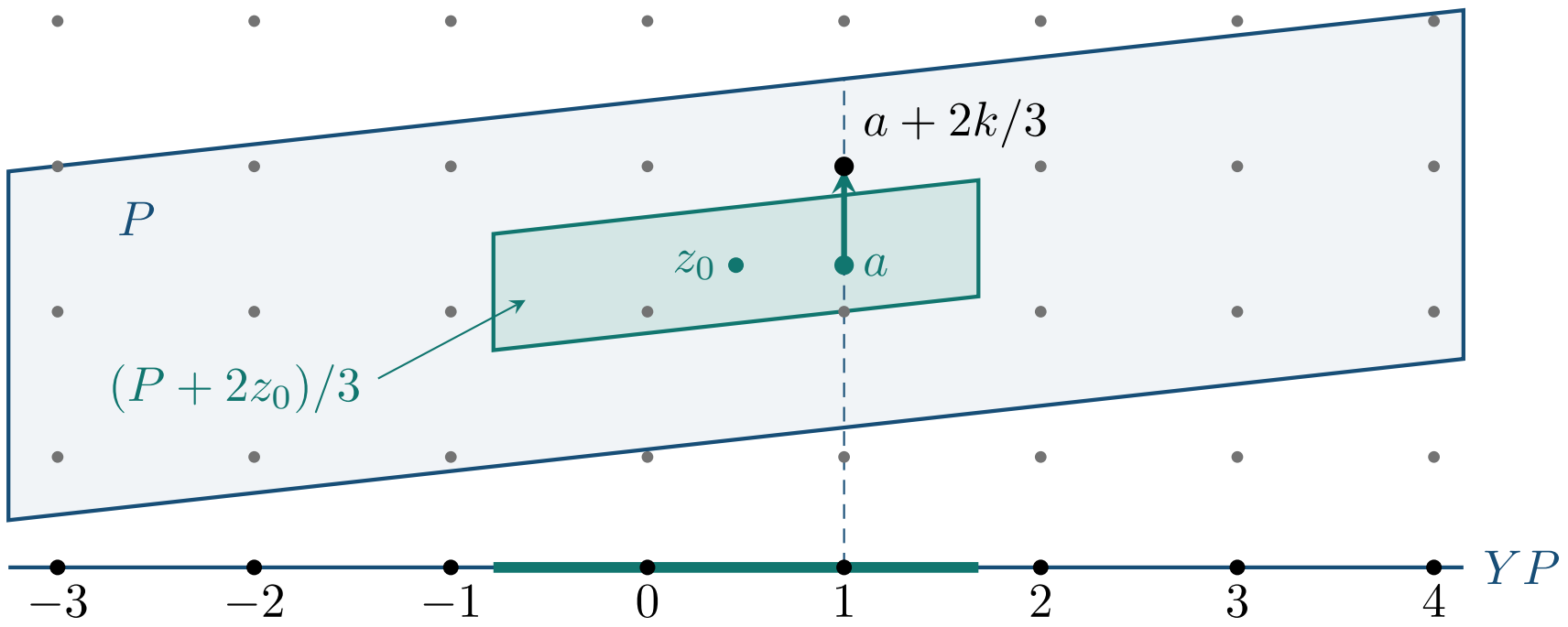

Since \(V=0\), no nonzero linear function of \(z\) is free.
By \Cref{sec:intro-cover}, every translate of one third of the
convex hull of the remaining candidates therefore contains an
integer point. Since the candidates lie in \(YP\), every translate
of \(YP/3\) does as well. The image of the smaller polytope
\((P+2z_0)/3\) under \(Y\) is a translate of \(YP/3\)
(\Cref{fig:cover}). Thus some point \(a=(p+2z_0)/3\) with
\(p\in P\) has \(Ya\) integral.
Rounding \(a\) yields an integer point
\[
                  a+\tfrac23 k=\tfrac13 p+\tfrac23(z_0+k)
                  \qquad (k\in K).
\]
Both \(p\) and \(z_0+k\) belong to \(P\), so their convex
combination belongs to \(P\) as well.

\subsection{Preserving the budget across recursive calls}\label{sec:overview-state}

In \Cref{sec:idea} each child interpolated on a subset of the
parent's candidates. In \Cref{sec:overview-algorithm} each child
chooses its own \(Y\). Suppose the parent projects onto
\(x_1+x_2\). The branch \(x_1+x_2=3\) then contains just one of
the parent's candidates. If the child projects onto \(x_1\),
however, it may have many candidates of its own.
Why should the budget for this one branch suffice?

\paragraph{Preserving polynomial relations.}
Suppose a linear function \(\ell\) takes only the values zero
and one on the candidates in a branch. Since \(\ell^2=\ell\)
on that branch, the two polynomials contribute only one column
to the parent's calculation of the score. If the child starts
over with a new set of candidates, it might count the two
columns separately.

We therefore pass the child a vector space \(H\) in which the
polynomial relations on its branch hold. In our example,
\(\ell\) and \(\ell^2\) correspond to the same vector in \(H\),
so the child counts them only once even if it chooses a
different projection.
We also pass the costs of the basis vectors and rules for
multiplying by linear functions. To compute the child's budget, we use the area as in
\Cref{fig:area}. At each cost limit \(c\), the height is the
number of basis vectors of \(H\) of cost at most \(c\).

When the child chooses a new \(Y\), each candidate \(z\) imposes
the additional equations \(Yx=z\). These equations may tell us
that two polynomials agree without determining their common
value. We impose the new relations on \(H\) to form a quotient
space \(Q_z\). If the relations force \(1=0\), we discard \(z\).
At any feasible integer point with \(Yx=z\), all the relations
must hold and the constant polynomial \(1\) must evaluate to one.

In \Cref{sec:idea}, evaluating a polynomial at a candidate gave
us a number. Here, fixing \(Yx=z\) may leave several possible
values of the polynomial, so the entry at \(z\) is instead a
vector in \(Q_z\). Each column thus belongs to
\(\bigoplus_z Q_z\), where the sum runs over the remaining candidates.

At the inherited prices, every column below the cutoff is the image of a single
vector in \(H\) of no greater cost. Indeed, multiplying by \(z_i\)
at each candidate amounts to multiplying by \((Yx)_i\) in \(H\)
before mapping \(H\) to \(\bigoplus_z Q_z\). This linear map cannot
increase the dimension of the span of the columns at any cost limit,
so the score at the inherited prices is at most the child's budget.

We now minimize the score by choosing a basis and prices for the
linear functions of \(z\), keeping the prices of the remaining
directions unchanged. The interpolation argument from
\Cref{sec:idea} still works because multiplying a column by a
polynomial \(f\) multiplies its entry in each \(Q_z\) by the
scalar \(f(z)\). We can therefore interpolate independently on
the branches without increasing the cost limit
(\Cref{lem:free-fibers}). On each branch we choose independent
columns in order of increasing cost to form a basis for the
space we pass to the next child (\Cref{sec:pass-state}).

\paragraph{One recursive call.}
We first use interpolation to choose \(Y\). If \(Y=0\), we can
already certify feasibility. Otherwise, we list the integer points
in \(YP\) and discard candidates that contradict the
polynomial relations inherited from the parent. If none remain,
the subproblem is infeasible.

We interpolate on the remaining candidates to choose the
directions to branch on. If no direction is free, we certify
feasibility as in \Cref{sec:overview-algorithm}. Otherwise, we
solve each subproblem recursively, passing along the polynomial
relations that hold on its branch.

\paragraph{Running time.}
To implement the algorithm we need to optimize over the basis
as well as the prices. Recall that \(x_1+x_2\) may take only
two values even when \(x_1\) and \(x_2\) each take many. If we
use the coordinate basis, making \(x_1+x_2\) free requires
making both \(x_1\) and \(x_2\) free. By including \(x_1+x_2\)
in the basis instead, we can make it free while keeping both
variables at positive prices.

To optimize over the basis and prices together, we represent
the price of a linear function by the rate at which a matrix
stretches it. Adapting the method of B\"urgisser et al.~\cite{BFGOWW},
we repeatedly rescale the matrices and then use lattice basis
reduction to recover a basis and prices with score within half
a unit of the minimum (\Cref{sec:optimizer}).

An error of half a unit is small enough to bound the size of
the search tree. But to round as in \Cref{sec:overview-algorithm},
we also need to know which directions are free. Even a small
positive price in place of zero can change which points lie in
the same fiber.

By strong convexity, any direction that is free at the minimum
must have a small price when the score is sufficiently close to
the minimum. We make the directions with sufficiently small
prices free and minimize the score again, requiring these
directions to remain free. We repeat until we can certify that
the prices we compute and the optimal prices under these
restrictions make exactly the same directions free.
\Cref{thm:covering} applies under these restrictions as well,
so we can round fractional points to integer points as in
\Cref{sec:overview-algorithm}.

Even along a single path in the search tree, repeated changes of
coordinates could cause the bit lengths of the coefficients to
grow by a large factor at each step. To prevent this growth from
accumulating, we recompute coordinates from the original constraints
and use lattice basis reduction to reconstruct \(H\) and the maps
for multiplication by linear functions (Appendices~\ref{app:charts}
and~\ref{app:rebuild}).

\begingroup\clubpenalty=10000
We also need to bound the dimension of the space we pass to each
child. Recall that each basis vector of cost \(c\) contributes
\(S-c\) to the score. As in \Cref{sec:idea}, we decrease the
cutoff \(S\) when the number of integer variables decreases,
reducing each basis vector's contribution to the score.
We chose \(b=3d\) so that eliminating one integer variable
decreases \(b\) by three. This leaves room to round the prices
and reconstruct \(H\) while still saving at least one unit of
the budget per basis vector (\Cref{sec:implementation}). Thus
the budget at the root also bounds the dimension of every space
we pass to a child.

In \Cref{sec:idea}, we set aside one unit of the budget for each
child, assuming we could minimize the score exactly. Since the
score we compute exceeds the minimum by at most half a unit,
we can still set aside at least half a unit for each child. Thus
\[
             \sum_u\bigl(L_{\mathrm{child},u}+\tfrac12\bigr)
                        \le L_{\mathrm{parent}}.
\]
The tree therefore has at most \(1+2L_{\mathrm{root}}=2^{O(n)}\)
nodes. Since both the number of candidates and the dimension of
\(H\) are at most \(2^{O(n)}\), and we have bounded the bit
lengths of the coefficients, each node takes
\(2^{O(n)}\poly(L)\) time. The same holds for the entire algorithm.\par
\endgroup

\section{Preliminaries}\label{sec:preliminaries}

We assume that numerical inputs are rational and encoded in binary.
Write \(L'\) for the bit length of the input to the current subproblem,
\(s_+=\max(s,0)\), and \(T^*\) for the adjoint of an operator \(T\).
A superscript \(\downarrow\) orders a list from largest to smallest,
so \(x_i^\downarrow\) is the \(i\)th largest entry of \(x\).

\paragraph{Arithmetic convention.}
We do linear algebra over \(\Q\). For matrices given by their
entries, bounds on minors ensure that we can perform Gaussian
elimination, compute determinants and bases of kernels, and
change bases in polynomial time. We account separately for the
growth in bit length under repeated updates.

We use the following results from the literature.

\begin{proposition}[Linear and integer coordinates {\cite[Theorems~5.3 and 13.4, Corollaries~5.3a--c]{Schrijver}}]\label[proposition]{ext:lp}
One can solve linear programs, compute Hermite normal forms
with their transformations, and solve integer linear equations in
polynomial time. If a system of linear equations has an integer solution, we can
represent all its integer solutions in the form \(x_0+B\Z^r\).
For any rational row space of dimension \(r\) in \(\R^d\), we can
choose \(Y\in\Z^{r\times d}\) with that row space and \(Y\Z^d=\Z^r\).
Indeed, use a basis of the space as the rows of \(A\) and clear
denominators. Compute \(AU=[B\ 0]\), with \(U\) unimodular and
\(B\) nonsingular. Since \(U^{-1}\) is also unimodular,
\(Y=B^{-1}A=[I\ 0]U^{-1}\) is integral and maps \(\Z^d\) onto \(\Z^r\).
\end{proposition}

\begin{lemma}[Farkas' lemma {\cite[Corollary~7.1f]{Schrijver}}]\label[lemma]{ext:farkas}
For a finite nonempty set \(D\subset\R^s\), a convex combination
of its vectors dominates \(a\) coordinatewise if and only if
\(\max_{x\in D}c\cdot x\ge c\cdot a\) for every \(c\ge0\).
\end{lemma}

\begin{theorem}[Bounding the variables {\cite[Section~5]{Lenstra83}}]\label[theorem]{ext:box}
Given a mixed-integer linear program, one can compute in polynomial
time a box containing a feasible solution whenever one exists.
\end{theorem}

\begin{theorem}[Lattice algorithms {\cite[Section~2]{DK}}]\label[theorem]{ext:dk}
Let \(P\subseteq\R^d\) be a convex body and \(\Gamma\) a lattice.
Write \(G(P,\Gamma)=\max_x|(x+P)\cap\Gamma|\) for the largest
number of lattice points in a translate of \(P\).
Let \(B_2^d\) be the Euclidean unit ball.
We are given a basis of \(\Gamma\), a point \(a\), radii \(0<r\le R\)
such that \(a+rB_2^d\subseteq P\subseteq a+RB_2^d\), and a weak
membership oracle for \(P\).
Given \(x\in\Q^d\) and \(\epsilon>0\), the oracle answers yes if
\(x+\epsilon B_2^d\subseteq P\) and no if \(x\notin P+\epsilon B_2^d\).
Otherwise either answer is allowed.
For a body \(B=-B\) symmetric about the origin, its gauge is the norm
\(\|x\|_B=\min\{t\ge0:x\in tB\}\). Write
\(d_B(\Gamma,x)=\min_{y\in\Gamma}\|x-y\|_B\). The bounds for the deterministic algorithms count
oracle calls and arithmetic operations on numbers of polynomial bit
length.
\begin{itemize}
\item \emph{Enumeration} \cite[Theorem~2.4]{DK}. For \(\epsilon>0\), list a set containing
\(P\cap\Gamma\) and contained in \((P+\epsilon B_2^d)\cap\Gamma\) in
\(G(P,\Gamma)2^{O(d)}\poly(L')\) time.
\item \emph{Sparsification} \cite[Definition~3.1 and Theorem~3.3]{DK}. For \(\tau>0\), compute a sublattice
\(\Gamma'\subseteq\Gamma\) with \(G(\tau B,\Gamma')=2^{O(d)}\) and
\(d_B(\Gamma',x)\le d_B(\Gamma,x)+\tau\) for every \(x\),
in \(2^{O(d)}\poly(L')\) time.
\end{itemize}
\end{theorem}

\begin{lemma}[Counting {\cite[Lemmas~2.1 and 2.3(2)]{DK}}]\label[lemma]{ext:count}
For convex bodies \(P,B\) with \(B=-B\), let \(N(P,B)\) be the minimum number
of translates of \(B\) that cover \(P\). For \(\lambda>0\),
\[
\begin{aligned}
 N(P,B)&\le\vol(P+B/2)/\vol(B/2),\\
 G(\lambda B,\Gamma)&\le (2\lambda+1)^d|B\cap\Gamma|. 
\end{aligned}
\]
For every \(P\), some \(z\in P\) satisfies
\(\vol((P-z)\cap(z-P))\ge2^{-d}\vol(P)\)
\cite[proof of Lemma~2.2]{DK}.
\end{lemma}

\begin{lemma}[Common bases {\cite[Examples~1.5, 1.11 and Proposition~1.14]{BE}}]\label[lemma]{ext:basis}
Given two nested sequences of subspaces of the same finite-dimensional
vector space, there is a basis such that every subspace in either
sequence is spanned by a subset of the basis. For rational subspaces,
we can compute such a basis by taking successive complements in their
intersections.
\end{lemma}

\begin{theorem}[Lattice reduction {\cite[Propositions~1.6, 1.26 and Remark~1.38]{LLL}}]\label[theorem]{ext:lll}
Given the rational Gram matrix of a basis of a lattice \(\Gamma\)
of rank \(r\), the Lenstra--Lenstra--Lov\'asz (LLL) algorithm with
its parameter set to \(3/4\) computes a basis \(b_i\) in polynomial time.
We call the output an LLL basis. Write \(\det\Gamma\) for the volume
of a fundamental parallelepiped and \(b_i^*\) for the Gram--Schmidt
vectors. Then
\[
 \prod_i\|b_i\|\le2^{r(r-1)/4}\det\Gamma,\qquad
 \|b_j\|\le 2^{(i-1)/2}\|b_i^*\|\quad(j\le i).
\]
\end{theorem}

\begin{lemma}[Singular values {\cite[Theorem~3.3.16(a)]{HJ}}]\label[lemma]{ext:sv}
If a matrix of rank less than \(i\) approximates \(M\) to within
\(\lambda\) in operator norm, then the \(i\)th largest singular value
of \(M\) is at most \(\lambda\).
\end{lemma}

\begin{theorem}[Semidefinite optimization {\cite[Theorem~1.1]{dKV}}]\label[theorem]{ext:sdp}
Consider the positive semidefinite matrices satisfying a system
of affine equations. Suppose we are given a feasible center
and radii \(0<r\le R\) such that, in the affine space,
the feasible set contains the ball of radius \(r\) and lies in the
ball of radius \(R\) about this center. We use the Frobenius norm,
the Euclidean norm of the list of matrix entries. For a linear
objective, one can find a rational feasible point whose value
is within \(\epsilon\) of the minimum. The running time is polynomial in the
data length, dimensions, \(\log(R/r)\) and \(\log(1/\epsilon)\).
\end{theorem}

We use the next three results only in \Cref{sec:covering}, where
we integrate a negative power of a sum of squared absolute values
of polynomials. Near a common zero, the integral depends on how
quickly the polynomials vanish and on the volume of the region
where they are small. The next theorem accounts for both by a
change of variables.

\begin{theorem}[Local integrability {\cite[Theorems~1.1 and 1.2]{Mustata}}]\label[theorem]{ext:lct}
Let \(g_j\) be regular functions, not all zero, on a smooth irreducible
complex affine variety \(T\), and let \(B>0\). We use \(T=(\C^*)^s\),
where \(\C^*=\C\setminus\{0\}\). Here the \(g_j\) are Laurent polynomials,
finite sums of monomials \(X^a\) with complex coefficients and possibly
negative integer exponents.

To compare the orders of vanishing of the \(g_j\), consider a proper birational
morphism \(\pi:\widetilde T\to T\) with \(\widetilde T\) smooth.
We call \(\widetilde T\) a \emph{smooth birational model} of \(T\).
The map \(\pi\) is an isomorphism between dense open subsets of
\(\widetilde T\) and \(T\). A \emph{prime divisor over \(T\)} is an irreducible
subvariety \(E\) of codimension one on such a \(\widetilde T\).
Near a general point of \(E\), choose a local
coordinate \(u\) with \(E=\{u=0\}\). For \(g\ne0\), the order of vanishing
\(\nu(g)=\ord_E(g\circ\pi)\) is the largest integer \(m\) for which
\(u^m\) divides \(g\circ\pi\) locally. Set \(\nu(0)=+\infty\).
The change of variables multiplies the volume element by
\(|\det d\pi|^2\). Write \(A_\nu=1+\ord_E\det d\pi\) for the
log discrepancy.
If \(\min_j\nu(g_j)\le B A_\nu\) for every such divisor, then
\((\sum_j|g_j|^2)^{-\alpha}\) is locally integrable for \(0<\alpha<1/B\).
\end{theorem}

For example, \(z_1\) and \(z_2\) vanish together only at the origin
in \(\C^2\). A change of variables lets us study this isolated zero
along a divisor. On \(|z_2|\le |z_1|\), write \(z_1=u\) and \(z_2=uv\)
with \(|v|\le1\). Both functions now vanish along \(u=0\), and the
Jacobian determinant is \(u\). Including the change in volume,
\((|z_1|^2+|z_2|^2)^{-\alpha}\) becomes
\(|u|^{2-2\alpha}(1+|v|^2)^{-\alpha}\).
Integration in \(u\in\C\) near zero is finite precisely when
\(\alpha<2\). Interchanging \(z_1\) and \(z_2\) covers the region
\(|z_1|\le |z_2|\).

In \Cref{sec:covering} we use a weight whose integral diverges at
\(\mathbf1\) to make a smooth function holomorphic without changing
its value there. For a smooth function \(f\), write
\(\bar\partial f=\sum_i(\partial f/\partial\bar z_i)\,d\bar z_i\).
Solving \(\bar\partial u=\bar\partial f\)
makes \(f-u\) holomorphic. The next theorem bounds the weighted
\(L^2\) norm of \(u\). A plurisubharmonic function is upper semicontinuous and
satisfies the submean inequality on every complex line. A domain
is pseudoconvex if it admits a continuous plurisubharmonic function
whose closed sublevel sets are compact in the domain.

\begin{theorem}[H\"ormander's theorem {\cite[Theorem~2.1]{Blocki}}]\label[theorem]{ext:hormander}
On a pseudoconvex domain in \(\C^s\), let \(\phi\) be plurisubharmonic and
let \(a\) be a locally square-integrable \(\bar\partial\)-closed \((0,1)\)-form.
If \(i\bar a\wedge a\le N i\partial\bar\partial\phi\) as currents for
a nonnegative locally bounded function \(N\) with \(\int N e^{-\phi}<\infty\), there is
a solution to \(\bar\partial u=a\) with \(\int|u|^2e^{-\phi}\le\int N e^{-\phi}\).
\end{theorem}

We can also restrict the exponents in the Laurent expansion of
the holomorphic function by choosing how the weight behaves as
the absolute values of the coordinates approach zero or infinity.

\begin{lemma}[Exponents in a Laurent expansion {\cite[Lemma~2.6]{Liu}}]\label[lemma]{ext:laurent}
Write \(X^a=\prod_i X_i^{a_i}\) for \(a\in\Z^s\).
Let \(R\subset\R^s\) be a full-dimensional compact convex body with
support function \(h_R(x)=\max_{a\in R}\langle a,x\rangle\).
Set \(X_i=\exp(x_i/2+i\theta_i)\), and let \(d\theta\) be Lebesgue
measure on \([0,2\pi)^s\). The holomorphic functions on
\((\C^*)^s\) square integrable for \(e^{-h_R(x)}dx\,d\theta\) have
orthogonal basis \(X^a\) for \(a\in\operatorname{int}(R)\cap\Z^s\).
\end{lemma}

Integration over the angles \(\theta_i\) makes distinct monomials
orthogonal. Since \(|X^a|^2=e^{\langle a,x\rangle}\), we need
\(\exp(\langle a,x\rangle-h_R(x))\) to be integrable on \(\R^s\).
If \(a\) lies in the interior of \(R\), a ball of radius \(\epsilon>0\)
about \(a\) lies in \(R\), so the integrand is at most
\(e^{-\epsilon\|x\|}\). Otherwise there is a nonzero \(y\) with
\(\langle a,y\rangle\ge h_R(y)\). Since
\(h_R(x+y)\le h_R(x)+h_R(y)\), the integrand never decreases
under translation by \(y\). The integral is then infinite, as we
see by summing over disjoint translates of a small ball.

\section{Interpolation with prices on linear functions}\label{sec:filtrations}

In ordinary interpolation a column lists the values of a monomial
at a finite set of points. In our algorithm, fixing the value
\(z\) of \(Yx\) may leave many choices of \(x\).
For example, fixing \(x_1+x_2\)
determines the value of every polynomial in \(x_1+x_2\) but need not
determine the value of \(x_1\). We use a vector space \(Q_z\) to
represent polynomials subject to the equations \(Yx=z\) and the
relations inherited from the parent. Since a child
starts with polynomials from its parent, we also account for the cost
of forming each polynomial before multiplying it by further factors.

\subsection{Filtrations and polynomial evaluations}
Let \(A\subset\Z^r\) be finite and let
\[
 Q=\bigoplus_{a\in A}Q_a,\qquad k=\dim Q>0,
\]
where the \(Q_a\) are vector spaces over \(\Q\) and we omit
zero summands.
For each \(a\in A\), the original variables may still vary, but
a polynomial \(f\) in the \(r\) coordinates of \(a\) has a fixed
value \(f(a)\). It acts on \(Q_a\) by multiplication by this scalar.
For complex coefficients we extend scalars to \(Q_a\otimes\C\).
We identify each linear function \(x\) with its coefficient vector,
so that \(x(a)=x^\top a\).
We start with a finite list of vectors \(g\in Q\), called \emph{generators}, and
multiply them by linear functions to produce columns. Each generator
has an initial cost \(h_g\in\Q_{\ge0}\).
Write \(g_a\) for the component of \(g\) in \(Q_a\). For each \(a\),
the vectors \(g_a\) span \(Q_a\) as \(g\) ranges over the generators.
At least one nonzero generator has an initial cost of zero. Ordinary interpolation
uses \(Q_a=\Q\) and the single generator \((1,\ldots,1)\).

\begin{definition}[Filtration]\label[definition]{def:filtration}
Assign prices \(v_i\in[0,1]\) to a basis \(x_1,\ldots,x_r\)
of the space of linear functions. The nested family of subspaces
\(E_{\le c}=\Span\{x_i:v_i\le c\}\), indexed by \(c\ge0\),
is a \emph{filtration}.
The price of a linear function \(x\) is the least \(c\) for which
\(x\in E_{\le c}\). Thus \(E_{\le0}\) consists of the free linear functions.
A basis is \emph{adapted} to the filtration if every \(E_{\le c}\),
\(c\ge0\), is spanned by a subset of the basis. We write \(v\) for the
filtration and, in an adapted basis, for the list of prices.
In existence statements we allow complex bases and real prices.
\end{definition}

For \(\alpha\in\Z_{\ge0}^r\), the column \(x^\alpha g\) has component
\(\prod_i x_i(a)^{\alpha_i}g_a\) in \(Q_a\) and costs \(v\cdot\alpha+h_g\).
Let \(Q_{\le c}\) be the span of all columns costing at most \(c\).
For \(j=1,\ldots,k\), let \(d_j\) be the least cost \(c\)
for which \(\dim Q_{\le c}\ge j\).
Changing the basis adapted to the filtration preserves \(Q_{\le c}\).
Indeed, in any adapted basis \(x_1,\ldots,x_r\), a linear function
whose price is \(q\) is a linear combination of the \(x_i\) with
\(v_i\le q\). Translating \(A\) also preserves \(Q_{\le c}\), since
both the translation and its inverse add constants to the \(x_i\)
and hence introduce no products of higher cost.

If a nonzero linear function is free, all its powers cost nothing.
Even in this case, we can compute \(Q_{\le c}\) by considering
only products of degree below \(k\).

\begin{lemma}[Selecting independent columns]\label[lemma]{lem:finite-columns}
The costs \(d_1,\ldots,d_k\) are finite and \(d_1=0\). For every \(c\), columns
of degree below \(k\) suffice to span \(Q_{\le c}\).
For a rational filtration with \(m\) generators, at most \(m+rk\)
linear independence tests suffice to find such bases at all costs.
\end{lemma}
\begin{proof}
For each \(a\in A\), a polynomial equal to one at \(a\) and zero
on \(A\setminus\{a\}\) projects the generators onto \(Q_a\). Their
projections span \(Q_a\), so the columns together span \(Q\).
Order the columns by cost, then degree, then lexicographically by
\((\alpha,g)\). Keep each column if it is independent of those
already kept. A discarded column is a linear combination of earlier
columns. Multiplying this relation by \(x_i\) preserves the order,
so we can discard the multiple as well. If we keep a
column of degree \(d\), we must also have kept the generator and
all \(d\) successive products used to form the column. Thus
\(d<k\).

Start with a list of the \(m\) generators. At each step, test the
first untested column in the order above. Whenever we keep a column
\(f\), add \(x_1f,\ldots,x_rf\) to the list. Each \(x_i f\) comes
after \(f\) even when the two columns have the same cost, because
\(x_i f\) has higher degree. We keep \(k\) columns
with costs \(d_1,\ldots,d_k\), so at most \(m+rk\) tests suffice.
\end{proof}

\subsection{Computing the score}

Each column selected in \Cref{lem:finite-columns} contributes to the
score from its cost up to the cutoff \(S(v)\). A column whose cost
is at least \(S(v)\) contributes nothing. For \(b\ge1\),
the cutoff and score are
\begin{equation}\label{eq:objective}
 \Psi(v)=\sum_{i=1}^r(3v_i+v_i^2),\quad
 S(v)=b+\Psi(v),\quad
 F(v)=\sum_{\ell=1}^k(S(v)-d_\ell(v))_+.
\end{equation}
If \(D_j(v)\) is the minimum sum of costs of \(j\) independent columns, then
\begin{equation}\label{eq:rank-integral}
 F(v)=\max_{1\le j\le k}\{jS(v)-D_j(v)\}
 =\int_0^{S(v)}\dim Q_{\le c}\,dc.
\end{equation}
The \(i\)th cheapest of any \(j\) independent columns costs at least
\(d_i\). Choosing columns greedily realizes the costs \(d_1,\ldots,d_j\)
simultaneously, so \(D_j=\sum_{i\le j}d_i\). Maximizing over \(j\)
includes precisely the positive contributions to the score, while
integrating counts column \(i\) from cost \(d_i\) up to the cutoff.

A list attaining \(D_j(v)\) may change with the prices. To study
how the score changes, we write \(jS(v)-D_j(v)\) as a maximum
over lists of \(j\) independent columns and differentiate \(jS(v)\)
minus the cost of a fixed list. The integral in \eqref{eq:rank-integral}
lets us compare scores when we know how the dimensions compare
at each cost.

\subsection{Free linear functions and the minimum score}

We will only approximate the minimum score. To determine which
linear functions can be free when the prices minimize the score,
we first bound how far the prices can move when the score changes
by a small amount near the minimum.
By \Cref{ext:basis}, any two filtrations \(v,w\) admit a basis
\(x_1,\ldots,x_r\) adapted to both. We define their midpoint
\((v+w)/2\) by assigning each \(x_i\) the average
\((v_i+w_i)/2\) of its two prices.

\begin{lemma}[Existence of a minimum and strong convexity]\label[lemma]{lem:strong-convexity}
The score attains a minimum even if we require every linear function in a
prescribed subspace \(Z\) to be free. For two filtrations \(v,w\),
expressed in a basis adapted to both,
\begin{equation}\label{eq:strong-convexity}
 F((v+w)/2)\le\tfrac12F(v)+\tfrac12F(w)-\tfrac14\|v-w\|_2^2.
\end{equation}
If \(v\) and \(w\) both make every function in \(Z\) free
and \(w\) minimizes the score under this constraint, then
\begin{equation}\label{eq:minimizer-gap}
 F(v)-F(w)\ge\tfrac12\|v-w\|_2^2.
\end{equation}
\end{lemma}
\begin{proof}
By \Cref{lem:finite-columns}, we need only consider the finitely many
pairs \((\alpha,g)\) with \(|\alpha|<k\). As the
basis varies, only finitely many patterns of linear dependence
among these columns can arise. For each basis, also note which \(x_i\) occur with a nonzero
coefficient in some function in \(Z\). Requiring all functions in \(Z\)
to be free forces \(v_i=0\) for these indices. The remaining prices
range over \([0,1]\).
Two bases that agree on which lists of columns are independent
and which prices must be zero yield the same score for every
permitted choice of prices. It therefore suffices to consider
finitely many bases. For each one the score is continuous on a
closed subset of \([0,1]^r\), so it attains a minimum.

In a fixed common basis, \(D_j\) is a minimum of affine functions and is
concave. Expanding the quadratic term at the midpoint, we obtain
\[
 jS((v+w)/2)-D_j((v+w)/2)
 \le\tfrac12F(v)+\tfrac12F(w)-\tfrac j4\|v-w\|_2^2.
\]
Maximizing over \(j\ge1\) yields \Cref{eq:strong-convexity}.
Every function in \(Z\) remains free at the midpoint, so
\(F((v+w)/2)\ge F(w)\). This proves \Cref{eq:minimizer-gap}.
\end{proof}

\begin{lemma}[Linear functions constant on fibers]\label[lemma]{lem:free-fibers}
Two points in \(A\) lie in the same fiber if every free function takes the same value at both.
For every \(c\), \(Q_{\le c}\) is the direct sum of its restrictions
to these fibers. Thus \(F\) is the sum of the scores on the fibers
when we use the same cutoff for all of them.
Consider the linear functions that are constant on each fiber. Setting all
their prices to zero cannot increase the score. If the prices
minimize the score, all such functions are already free.
\end{lemma}
\begin{proof}
For each fiber, interpolation in the free linear functions produces a polynomial
equal to one on that fiber and zero on the others. Multiplying a
column by this polynomial sets its entries outside the fiber to zero
without increasing its cost. Every linear function that is constant on each fiber
agrees on \(A\) with a linear combination of
these polynomials. Thus we can already multiply by any such function
without increasing the cost. Choose a basis adapted to the filtration and
to the space of all such functions. Setting their prices to zero preserves
\(Q_{\le c}\) for every \(c\). If any price changes,
the cutoff \(S=b+\Psi\) decreases while the costs \(d_j\) stay fixed.
No summand increases, and the first summand \((S-d_1)_+=S\) decreases strictly.
\end{proof}

\begin{example}[Points on a line]\label[example]{ex:line}
Consider interpolation on \(k\) distinct integers, starting with
the constant polynomial \(1\) and cost \(h_1=0\). The powers \(1,x,\ldots,x^{k-1}\) have costs
\(0,v,\ldots,(k-1)v\). At \(v=0\) all contribute to the score, so
\(F'(0+)=k(3-(k-1)/2)\). By convexity, \(v=0\) is optimal when
\(k\le7\). For \(k\ge8\) the minimizing price is positive and
the interval spanned by the \(k\) integers has length at least seven.
Even after division by three, every translate contains an integer.
We will use the analogous implication in higher dimension.
\end{example}

\subsection{From interpolation to rounding}
To preserve the values of the free linear functions when rounding,
we can move only in their common kernel \(U\). Two points in the
same fiber agree on every free linear function, so their difference
lies in \(U\). We use these differences to bound how far we need to move.

In each fiber, choose a point and subtract it from every point in
that fiber. Let \(D\) be the convex hull of the differences from
all fibers. We can choose the filtration so that its score is
arbitrarily close to the minimum and every \(x\in U\) differs
from some integer point \(z\in U\) by a vector \(x-z\in D/3\).

\begin{theorem}[Interpolation and rounding]\label{thm:combined}
Given the set \(A\), generators, and initial costs of this section,
\(b\ge1\), and \(0<\epsilon<1\), one can
deterministically find a rational filtration \(v\) with
\(F(v)\le\min F+\epsilon\) having the following property.
Let \(Y\in\Z^{p\times r}\) have rows spanning the functions that are free under \(v\)
and satisfy \(Y\Z^r=\Z^p\).
Set \(U=\ker_\R Y\) and \(\Lambda=U\cap\Z^r\). In each nonempty
fiber \(A_y=\{a\in A:Ya=y\}\), choose a point \(a_y\). Then
\[
     \tfrac13\conv\Big(\bigcup_y(A_y-a_y)\Big)+\Lambda=U.
\]
In particular, differences of points in the same fiber span \(U\). The running time is
polynomial in the input length and in \(k,r,b,\max_g h_g,1/\epsilon\).
\end{theorem}

\Cref{sec:covering} proves the identity in \Cref{thm:combined} for a minimizing filtration,
even when we require all functions in a subspace \(Z\) to be free.
A small error in the score alone can change the fibers. In
\Cref{sec:optimizer} we compute a filtration within \(\epsilon\)
of the minimum with an additional property. If we require its free
functions to remain free, some minimizer under this constraint has
precisely the same free functions. The two filtrations then have the same
fibers, so the identity holds for both.

\section{Why optimal prices allow rounding}\label{sec:covering}

On the line, a positive price at the minimum forces the points in \(A\) to
span an interval long enough that every translate of one third of
it contains an integer. We prove the same assertion in higher
dimensions for the convex hull of \(A\) when all prices are
positive. If some nonzero linear functions are free, we apply the argument to
differences of points in the same fiber, working in the common
kernel of the free functions.

We use each \(a\in A\) as the exponent of a Laurent monomial \(X^a\).
Removing factors from the columns forces the polynomials we construct
to vanish to high order at \(\mathbf1=(1,\ldots,1)\), the identity
under coordinatewise multiplication. Restoring the factors by
differentiation bounds the order to which all the polynomials can
vanish along any one divisor. Together these properties
let us use H\"ormander's theorem to construct a nonzero holomorphic
function whose Laurent expansion has all its exponents in a small
neighborhood of the desired translate.

\begin{theorem}[Rounding at optimal prices]\label{thm:covering}
Let $A\subseteq\Z^r$ and let the interpolation space, generators, and initial costs be as
in \Cref{sec:filtrations}. Let $b\ge1$. Suppose $v$
minimizes $F$ among filtrations for which every function in a
prescribed subspace is free. Suppose the free functions under $v$ span a rational subspace.
Let $Y\in\Z^{p\times r}$ have rows spanning this subspace and satisfy
$Y\Z^r=\Z^p$. Set
\[
 U=\ker_{\R}Y,\qquad \Lambda=U\cap\Z^r.
\]
For each nonempty fiber $A_y=\{a\in A:Ya=y\}$, choose a point
$a_y\in A_y$. Then
\[
 P_Y=\conv\biggl(\bigcup_{y: A_y\ne\varnothing}(A_y-a_y)\biggr)
 \quad\text{satisfies}\quad
 \tfrac13 P_Y+\Lambda=U.
\]
In particular, if no nonzero linear function is free, then
\[
 \tfrac13\conv(A)+\Z^r=\R^r.
\]
\end{theorem}

\subsection{Reduction to positive prices}\label{sec:positive-prices}
Our goal is to reduce the problem to \(U=\ker Y\), where the free
functions vanish.
To move each fiber into \(U\) independently, first replace each
generator by its restrictions to the fibers, keeping the initial
cost unchanged. By \Cref{lem:free-fibers} each restriction has
at most the original cost, and adding the restrictions recovers
the generator. Thus splitting the generators preserves \(Q_{\le c}\)
for every \(c\) as long as the rows of \(Y\) are free.

Each generator is now supported on a single fiber, so we can
translate each \(A_y\) by \(-a_y\) without changing the other
fibers. Translating in either direction preserves \(\dim Q_{\le c}\)
for every \(c\). We express the differences in a basis of
\(\Lambda\), identifying \(\Lambda\) with \(\Z^s\) for \(s=\dim U\).
If several points coincide after translation, we take the direct
sum of their spaces \(Q_a\).

The free functions vanish on \(U\), so every nonzero linear
function on \(U\) has positive price. The filtration on \(U\)
still minimizes the score. Indeed, we can extend any filtration
on \(U\) to the original coordinates by keeping the rows of \(Y\)
free. This preserves the cutoff and \(\dim Q_{\le c}\) for every
\(c\), so a smaller score on \(U\) would contradict minimality
in the original coordinates.

The convex hull \(P\) of the translated points is \(P_Y\) in these
coordinates. If \(s=0\), the origin alone covers \(U\). For \(s>0\),
write the prices, their sum, and the cutoff as
\[
 w_1,\ldots,w_s\in(0,1],\qquad
 W=\sum_{i=1}^s w_i,\qquad
 S=b+\sum_{i=1}^s(3w_i+w_i^2).
\]
Choose a basis \(x_1,\ldots,x_s\) adapted to the filtration and
let \(L\in\operatorname{GL}_s(\C)\) have the coefficients of \(x_i\) in row \(i\),
so that \(x_i(a)=(La)_i\) for each translated point \(a\). Write \(k=\dim Q\).

\subsection{Laurent polynomials}

Associate the monomial \(X^a\) with each lattice point \(a\). To find
a lattice point in a translate of \(P/3\), it suffices to find a nonzero
Laurent polynomial whose exponents lie in that translate. We first
construct a family of Laurent polynomials with exponents in \(MP\).
By controlling their orders of vanishing at the identity and along
divisors, we show that every translate of \((M/B)P\) contains a
lattice point. We will choose \(B=3M\).

On the complex torus \(\mathbb T=(\C^*)^s\), take local coordinates
\(\log X=L^\top z\) about \(\mathbf1\). In these coordinates
\(X^a=\exp(\sum_i z_i x_i(a))\), so differentiating in \(z_i\)
multiplies \(X^a\) by \(x_i(a)\). To measure the order of vanishing at
\(\mathbf1\), we assign the monomial \(z^\gamma\) weight
\(w\cdot\gamma\). Write \(\ord_w G\) for the least weight of a
monomial with nonzero coefficient in the Taylor series of \(G\). The zero function has order \(+\infty\).
For a divisor on a smooth birational model of the torus, \(\nu\)
denotes the order of vanishing along that divisor. The log discrepancy \(A_\nu\) is
one plus the order of vanishing of the Jacobian determinant (\Cref{ext:lct}). Write
\(\nu(\cG)=\min_{G\in\cG}\nu(G)\).
We prove the following lemma at the end of the section.

\begin{lemma}[Integer points in translates of a convex body]\label[lemma]{lem:covering-analytic-extraction}
Let $s\ge1$, let $P\subseteq\R^s$ be compact and convex, let $M,B$ be positive
integers, and let $\cG$ be a finite family of Laurent polynomials on
$(\C^*)^s$ containing a nonzero member. Assume the following conditions.
\begin{enumerate}
\item All exponents with nonzero coefficients belong to $MP$.
\item In local coordinates $\log X=L^\top z$ with
   $L\in\operatorname{GL}_s(\C)$, every $G\in\cG$ satisfies
   $\ord_w G\ge BW$ for positive weights $w_i$ and
   $W=\sum_i w_i$.
\item For every divisor over $(\C^*)^s$, we have $\nu(\cG)\le BA_\nu$.
\end{enumerate}
Then every translate of $(M/B)P$ contains a point of $\Z^s$.
\end{lemma}

To find an integer point in a translate of \((M/B)P\), we construct
a nonzero holomorphic function whose Laurent exponents lie in a
prescribed neighborhood of the translate. Each exponent is an
integer point. By \Cref{ext:laurent}, we can restrict the possible
exponents by requiring the function to be square integrable with
a suitable weight.

We start with a smooth function \(\chi\) equal to one near
\(\mathbf1\) and zero outside a compact set. By H\"ormander's
theorem, we can solve \(\bar\partial u=\bar\partial\chi\) with
\(u\) square integrable for a suitable weight. Then \(\chi-u\)
is holomorphic. We want \(u(\mathbf1)=0\) so that \(\chi-u\)
still equals one at \(\mathbf1\).

For \(0<\alpha<1/B\), the third condition and \Cref{ext:lct} imply
that \((\sum_{G\in\cG}|G|^2)^{-\alpha}\) is locally integrable
everywhere, including at \(\mathbf1\). We multiply by
\(\|X-\mathbf1\|^{-2\eta}\) to make the integral diverge at
\(\mathbf1\) alone. Since \(u\) is holomorphic near \(\mathbf1\),
square integrability with this weight forces \(u(\mathbf1)=0\).

The second condition lets us take \(\eta\) arbitrarily small as
\(\alpha\) approaches \(1/B\), limiting the effect of the extra
factor on how fast the weight grows at infinity. By the first
condition we can then confine the exponents of \(\chi-u\) to an
arbitrarily small neighborhood of the chosen translate of \((M/B)P\).

To see why we must also consider vanishing along divisors, take
\(L=I\), \(B=3\), and \(w_1=w_2=1\). Both \((X_1-1)^3(X_2-1)^3\)
and \((X_1-1)^6\) vanish to order six at \(\mathbf1\). For the first
polynomial the convex hull of the exponents is \([0,3]^2\).
After scaling by \(1/3\), every translate of this square contains
an integer point. For the second polynomial the exponents lie on
a line. The third condition rules out this polynomial because it
vanishes to order six along \(X_1=1\), where \(BA_\nu=3\).

\subsection{Choosing the factors to remove}
To prove that every translate of \((M/B)P\) contains an integer
point, we need polynomials whose monomials in the Taylor expansion
have weight at least \(BW\). We will construct them by removing
\(B\) copies of each linear function in total across \(M\) columns.
We first show why a minimum of the score supplies enough copies.

Let \(I\) be a list of \(j\) pairs \((g,\alpha)\) indexing
linearly independent columns \(x^\alpha g\) of degree below \(k\).
We call \(I\) \emph{maximizing} if
\[
 jS-\sum_{(g,\alpha)\in I}(h_g+w\cdot\alpha)=F(w).
\]
By \Cref{eq:rank-integral}, the score \(F(w)\) is the maximum of the
left side over all such lists. Every maximizing list of length \(j\)
has minimum total cost \(D_j=\sum_{l\le j}d_l\).

\begin{lemma}[Balanced exponents]\label[lemma]{lem:covering-balanced-bases}
There is a positive integer \(M\) for which the following holds
after any change of basis within groups of linear functions of
equal price. We can choose maximizing lists with \(M\) columns in
total, allowing repetitions. For each occurrence of \(x^\alpha g\),
we can choose an integer vector \(0\le\delta\le\alpha\) specifying
how many copies of each \(x_i\) to remove, so that
\begin{equation}\label{eq:covering-balanced-letters}
       \sum_{\text{all columns}}\delta=B\mathbf1,\qquad B=3M .
\end{equation}
\end{lemma}
\begin{proof}
Fix the basis and any \(c\ge0\). Since \(w>0\), we can decrease the
prices to \(w-\epsilon c\) for sufficiently small \(\epsilon>0\).
For a maximizing list \(I\), the derivative at \(\epsilon=0\) of its
contribution to the maximum is
\(\sum_{(g,\alpha)\in I}c\cdot\alpha-|I|c\cdot(3\mathbf1+2w)\).
Since \(w\) minimizes the score, the right derivative of
\(F(w-\epsilon c)\) at \(\epsilon=0\) is nonnegative. This derivative
is the largest of the derivatives over the maximizing lists.
For a list \(I\) attaining it, dividing by \(|I|\) yields
\[
 c\cdot E_I\ge c\cdot(3\mathbf1+2w),\qquad
 E_I=|I|^{-1}\sum_{(g,\alpha)\in I}\alpha .
\]
The list \(I\) may depend on \(c\). Since the inequality holds
for some list for every \(c\ge0\), \Cref{ext:farkas} implies that
a single convex combination of the averages \(E_I\) dominates
\(3\mathbf1+2w\). We may therefore choose rational convex weights
\(\lambda_I\) with \(\sum_I\lambda_I E_I>3\mathbf1\) coordinatewise.
Choose \(M\) to clear the denominators of \(\lambda_I/|I|\) and
take \(M\lambda_I/|I|\) copies of \(I\). The exponents sum to at
least \(3M\) in each coordinate, so we can choose the \(\delta\)'s
one coordinate at a time. Since \(|I|\le k\) and the monomials have
degree below \(k\), only finitely many sets of pairs \((|I|,E_I)\)
can arise. A common multiple of the integers \(M\) chosen for these sets works
for every basis. The algorithm never constructs these lists, so its
running time is independent of \(M\).
\end{proof}

\subsection{Removing factors and restoring independence}

Removing factors lowers the costs of the columns but can destroy
their independence. We encode each translated point \(a\) by \(X^a\) so that
differentiation can restore the original columns. This will let us
use their independence to control vanishing along divisors.

Let \(T_X\) act on each summand \(Q_a\) by multiplication by \(X^a\). The vector fields
\(\partial_i=\partial/\partial z_i\) extend to the torus as
\(\sum_j L_{ij}X_j\partial/\partial X_j\), so
\(\partial_i(T_X f)=T_X x_i f\) for constant \(f\in Q\).
Choose a basis \((\ell_m)_{m=1}^k\) of \(Q^*\) such that \(\ell_m\)
annihilates all columns of cost below \(d_m\), for instance by taking
the dual of a basis selected as in \Cref{lem:finite-columns}. For any column \(f\) whose cost is \(q\), even in a
different adapted basis, we have
\begin{equation}\label{eq:covering-taylor-bound}
     \ord_w\ell_m(T_X f)\ge d_m-q .
\end{equation}
The derivative \(\partial^\gamma\) of \(\ell_m(T_X f)\) at the identity equals
\(\ell_m(x^\gamma f)\) and vanishes when \(w\cdot\gamma+q<d_m\).

\begin{example}[Eight points]\label[example]{ex:eight}
In \Cref{ex:line}, take \(A=\{0,\ldots,7\}\).
The eight powers \(x^j\), \(0\le j\le7\), give the lower bound
\(8S-28w=8b-4w+8w^2\) on \(F(w)\). At \(w=1/4\) this expression
is smallest and \(S=b+13/16>7w\), so all eight columns contribute
to \(F(w)\). Thus \(w=1/4\) minimizes \(F\).

Take \(M=8\) and \(B=24\). Remove all factors from the first four
powers and leave one factor \(x\) in each of the last four. This
removes \(28-4=24\) factors in total. Write
\((\Delta f)(a)=f(a+1)-f(a)\) for the forward difference of \(f\).
For \(j=0,\ldots,7\), let \(\ell_{j+1}(f)=(\Delta^j f)(0)\).
Since \(\Delta\) lowers the degree of a nonconstant polynomial and
sends constants to zero, \(\ell_{j+1}\) vanishes on powers of degree below \(j\).
By the binomial formula, \(\ell_{j+1}(T_X1)=(X-1)^j\).
Applying \(X\,d/dX\), we find
\(\ell_{j+1}(T_Xx)=jX(X-1)^{j-1}\) for \(j>0\).
Multiplying the first expression for \(0\le j\le3\) and the second
for \(4\le j\le7\), we get
\(840 X^4(X-1)^{24}\). Its only zero on the torus is at the identity,
where the first nonzero term has weight \(24w\).

Removing the factors leaves four copies each of \(1\) and \(x\),
so the matrix of their evaluations has repeated columns and its
determinant vanishes. After applying \(T_X\), differentiate
each column with \(X\,d/dX\) once for each factor removed.
This restores the independent columns \(T_X x^j\).
\end{example}

To bound the order of vanishing along each divisor, we may use
a different polynomial for each one. Let \(\cG\) be a basis of
the space of Laurent polynomials \(G\) whose exponents lie in
\(MP\) and for which \(\ord_w G\ge BW\). This space has finite dimension
since \(P\) is bounded. Every polynomial in the space vanishes
along a given divisor to at least the minimum order of the basis
elements. It therefore suffices to find one polynomial whose order
along that divisor is at most \(BA_\nu\).

\begin{lemma}[Orders of vanishing along divisors]\label[lemma]{lem:covering-divisorial-bound}
The space spanned by \(\cG\) is nonzero and
\(\nu(\cG)\le BA_\nu\) for every divisor over \(\mathbb T\).
\end{lemma}
\begin{proof}
Fix a divisor \(E\) given locally by \(u=0\). We construct a
polynomial \(G\) in the span of \(\cG\) with \(\nu(G)\le BA_\nu\).
We restore the
removed factors using derivatives that never lower the order of
vanishing along \(E\). An upper bound on the order after
differentiation will then apply before differentiation as well.

Removing a factor whose price is \(w_i\) raises our lower bound on
\(\ord_w G\) by \(w_i\). The term that
restores that factor is multiplied by \(u^{c_i}\), contributing
\(c_i\) to its order along the divisor. We choose the derivatives
so that \(\sum_i c_i=A_\nu\). With \(B\) factors removed for each
coordinate, we will have \(\ord_w G\ge B\sum_i w_i=BW\) at the
identity and \(\nu(G)\le B\sum_i c_i=BA_\nu\) along the divisor.

\paragraph{Choosing the derivatives.}
On a smooth birational model \(\pi\) carrying the divisor, choose
holomorphic coordinates \((u,y_2,\ldots,y_s)\) near a general smooth
point of the divisor, so that the divisor is \(u=0\).
The vector fields \(u\partial_u\)
and \(\partial_{y_j}\) do not lower the order of vanishing along \(u=0\).
Form a matrix whose columns are the images of these vector fields
under \(d\pi\), expressed in the basis \(\partial_1,\ldots,\partial_s\)
on the torus. Row \(i\) lists the coefficients of \(\partial_i\)
in these images. We assign this row the price \(w_i\).
Replacing \(\partial_u\) by \(u\partial_u\) multiplies one column
of the Jacobian by \(u\), raising the order of its determinant
from \(A_\nu-1\) to \(A_\nu\) by \Cref{ext:lct}.

We process the rows in order of decreasing price so that when we
restore a factor whose price is \(w_i\), any extra terms involve factors
of lower price. These terms will vanish when we expand the minor
of the restored columns. Indeed, replacing even one factor by a
cheaper one makes the total cost too small for the columns to be
independent.

We group the rows by price and process one block at a time.
In the first block with unused rows, we choose a nonzero pivot
of smallest order \(c_i\) among the unused entries. We move it to
the diagonal by permuting rows within the block and permuting
unused columns. On a sufficiently small neighborhood, the pivot
is \(u^{c_i}\) times a holomorphic function with no zeros, so it
divides every unused entry of the block. Subtracting holomorphic
multiples of the pivot column then sets the entries to the right
of the pivot in its row to zero.

Since the determinant is not identically zero, we can repeat this
procedure until every row has a pivot. In each diagonal block,
factoring \(u^{c_i}\) out of the portion of column \(i\) in that
block leaves a lower triangular matrix with nonzero diagonal.
The vector fields \(D_i\) defined by the column operations do
not lower the order of vanishing along the divisor and satisfy
\begin{equation}\label{eq:covering-triangular-fields}
 D_i=u^{c_i}\sum_{j:w_j=w_i} C_{ji}\partial_j
   +\sum_{j:w_j<w_i}a_{ji}\partial_j,
 \qquad \sum_i c_i=A_\nu .
\end{equation}
The coefficients \(C_{ji}\) and \(a_{ji}\) are holomorphic, and
\(C\) is block diagonal and invertible. Equation~\eqref{eq:covering-triangular-fields}
applies to functions pulled back by \(\pi\).
Column operations preserve the order of the determinant, which is
now the sum of the pivot orders \(c_i\).

\paragraph{Restoring the removed factors.}
The coefficients of the linear functions \(R_i=\sum_{j:w_j=w_i}C_{ji}x_j\)
vary over the neighborhood. Choose \(p\in E\) in this neighborhood,
and set \(r_i=R_i(p)\). Since \(C(p)\) is invertible and combines
only functions of equal price, we can apply
\Cref{lem:covering-balanced-bases} in the basis \(r_i\).
For each \(r^\alpha g\) of cost
\(q=h_g+w\cdot\alpha\) in a chosen list, remove the factors specified by \(\delta\)
to obtain \(f=r^{\alpha-\delta}g\). Then
\[
      \ord_w\ell_m(T_X f)\ge d_m-q+w\cdot\delta .
\]
For a holomorphic vector-valued function \(v\) on this neighborhood,
the product rule reads
\[
 D_i(T_Xv)=T_X\left(D_iv+u^{c_i}R_i v+
                    \sum_{j:w_j<w_i}a_{ji}x_j v\right).
\]
Consequently any composition \(D^{[\delta]}\) that uses each
\(D_i\) exactly \(\delta_i\) times satisfies
\begin{equation}\label{eq:restore}
 D^{[\delta]}(T_X f)=
 T_X\bigl(u^{c\cdot\delta}R^\delta f+
     \text{a holomorphic combination of columns of cost below }q\bigr).
\end{equation}
Only the term \(u^{c_i}R_i v\) can add the full \(w_i\) to the cost.
Each \(x_j\) in the sum has a price of \(w_j<w_i\), and differentiating
a holomorphic coefficient leaves the cost unchanged. Since each
later derivative adds at most its own price, all other terms in
\Cref{eq:restore} have cost below \(q\).

\paragraph{Taking a minor.}
Fix one chosen list \(I\) of length \(j\). A minor of the
differentiated columns will bound the order along the divisor
of a product of entries before differentiation. Since the columns in \(I\) are independent and
\(T_{\pi(p)}\) is invertible, we can choose \(j\) functionals
\(\ell_m\), \(m\in J\), for which the matrix with entries
\(\ell_m(T_{\pi(p)}r^\alpha g)\) is nonsingular. Apply these
functionals to the differentiated columns in \Cref{eq:restore}. Express each \(R_i\) as a linear combination of the \(x_j\)
with \(w_j=w_i\). In the multilinear expansion of the minor,
replacing any column by one of lower cost leaves a list whose total
cost before applying \(T_X\) is below \(D_j\). This list is dependent
by the definition of \(D_j\), so the term vanishes. Thus the minor is
\[
 u^{\sum_{I}c\cdot\delta}
   \det\bigl[\ell_m(T_X R^\delta f)\bigr]_{m\in J,\ (g,\alpha)\in I}.
\]
At \(p\), the determinant remaining after we factor out
\(u^{\sum_I c\cdot\delta}\) equals the nonzero minor used to choose \(J\).
Hence the minor of the differentiated columns has order
\(\sum_I c\cdot\delta\) along \(E\).

Expand the minor of the differentiated columns as a sum over
permutations. At least one product in this sum has order at most
\(\sum_I c\cdot\delta\) along \(E\). For the same permutation,
take the product of the entries \(\ell_m(T_X f)\) before
differentiation. Since the functionals \(\ell_m\) commute with
differentiation and none of the \(D_i\) lowers the order of an
entry along \(E\), this product also has order at most
\(\sum_I c\cdot\delta\).
By \Cref{eq:covering-taylor-bound}, each monomial in the Taylor
series of the selected product has weight at least
\[
 \sum_{m\in J}d_m-D_j+\sum_I w\cdot\delta
      \ \ge\ \sum_I w\cdot\delta ,
\]
since \(D_j\) sums the \(j\) smallest costs \(d_i\).
For each copy of each list \(I\), select a product before
differentiation with order at most \(\sum_I c\cdot\delta\) along \(E\).
Let \(G\) be the product over all these lists.
Each of its \(M\) factors is supported in \(P\).
By \Cref{eq:covering-balanced-letters}, \(\ord_w G\ge BW\) at the
identity and \(\nu(G)\le B\sum_i c_i=BA_\nu\) along the divisor.
Thus \(G\) is a nonzero polynomial in the span of \(\cG\).
\end{proof}

\subsection{Finding a lattice point}

Starting with a smooth function \(\chi\) equal to one near
\(\mathbf1\), we use H\"ormander's theorem to find \(u\) such that
\(\chi-u\) is holomorphic. We choose the weight so that \(u\)
vanishes at \(\mathbf1\) and the growth of \(\chi-u\) at infinity
confines its Laurent exponents to a body approaching the chosen
translate of \((M/B)P\).

\begin{proof}[Proof of \Cref{lem:covering-analytic-extraction}]
Let \(H=\sum_{G\in\cG}|G|^2\). By \Cref{ext:lct} applied to the
polynomials in \(\cG\), \(H^{-\alpha}\) is locally integrable for
\(0<\alpha<1/B\).
Fix \(v\in\R^s\) and let \(\alpha\uparrow1/B\). Set
\(w_*=\min_i w_i\) and \(\eta=2W(1-\alpha B)/w_*\), and use the
plurisubharmonic weight
\[
 \phi=\alpha\log H+\eta\log\|X-\mathbf1\|^2+
    \eta\log(1+\|X\|^2)+2\langle v+\mathbf1,\log|X|\rangle .
\]
The third term makes the complex Hessian of \(\phi\) positive
definite where we apply H\"ormander's theorem. The last term
leaves the complex Hessian unchanged. In the change of variables
below, the \(\mathbf1\) in \(v+\mathbf1\) cancels the exponential
factor in the Jacobian, leaving \(v\) to shift the set of possible
Laurent exponents.

The weight \(e^{-\phi}\) is locally
integrable away from \(\mathbf1\). On \(|z_i|\le r^{w_i}\), each \(G\) is \(O(r^{BW})\) because
\(\ord_w G\ge BW\). Hence \(H=O(r^{2BW})\), and \(\|X-\mathbf1\|=O(r^{w_*})\).
The region \(|z_i|\le r^{w_i}\) has volume comparable to \(r^{2W}\),
so the integral of \(e^{-\phi}\) over it is at least a positive constant times
\(r^{2W(1-\alpha B)-2\eta w_*}=r^{-2W(1-\alpha B)}\), which tends to infinity as
\(r\downarrow0\).

Choose a smooth compactly supported function \(\chi\) on the torus equal to
one near \(\mathbf1\). Apply \Cref{ext:hormander} to
\(\bar\partial\chi\). The torus is pseudoconvex since the
plurisubharmonic function \(\sum_i(|X_i|^2+|X_i|^{-2})\) has compact
sublevel sets. On the support of \(\bar\partial\chi\), the complex
Hessian of the third term of \(\phi\) is uniformly positive definite.
The other terms are plurisubharmonic, so the same lower bound holds
for the complex Hessian of \(\phi\). We can therefore take the
function \(N\) in \Cref{ext:hormander} to be a sufficiently large
constant on the support of \(\bar\partial\chi\) and zero elsewhere.
The support is compact and avoids \(\mathbf1\), so local integrability
away from \(\mathbf1\) implies \(\int N e^{-\phi}<\infty\).
Since \(\bar\partial\chi=0\) near \(\mathbf1\), the solution \(u\)
is holomorphic there.
If \(u(\mathbf1)\ne0\), then \(|u|\) is bounded away from zero
near \(\mathbf1\), contradicting \(\int |u|^2e^{-\phi}<\infty\)
by the divergence just proved. Thus \(f=\chi-u\) is holomorphic on the torus,
\(f(\mathbf1)=1\), and \(|f|^2e^{-\phi}\) is integrable outside a compact set.

To locate the Laurent exponents of \(f\), we compare the weight with
the one in \Cref{ext:laurent}. Let \(x=2\log|X|\),
\(\Delta=\conv(0,e_1,\ldots,e_s)\), and \(R_\alpha=v+\alpha MP+2\eta\Delta\).
Since the exponents of every \(G\in\cG\) lie in \(MP\), we have
\(H\le C e^{M h_P(x)}\). The quantities \(\|X-\mathbf1\|^2\) and \(1+\|X\|^2\) are each at
most \(C e^{h_\Delta(x)}\). Consequently
\[
       \phi-\langle\mathbf1,x\rangle
          \le h_{R_\alpha}(x)+O_\alpha(1).
\]
Euclidean volume in these coordinates is
\(2^{-s}e^{\langle\mathbf1,x\rangle}dx\,d\theta\), so
\(|f|^2 e^{-h_{R_\alpha}(x)}\) is integrable against \(dx\,d\theta\)
outside a compact set and hence everywhere by continuity.
The body \(R_\alpha\) has interior because \(\eta>0\).
Since \(f(\mathbf1)=1\), at least one Laurent coefficient is nonzero.
By \Cref{ext:laurent}, its exponent is an integer point in \(R_\alpha\). As \(\alpha\uparrow1/B\), the bodies \(R_\alpha\) converge to
\(v+(M/B)P\) and remain bounded, so only finitely many integer points
can occur. Along a subsequence, the same integer point belongs
to every \(R_\alpha\) and hence to the limit \(v+(M/B)P\).
\end{proof}

\begin{proof}[Proof of \Cref{thm:covering}]
After the reduction in \Cref{sec:positive-prices}, if \(s=0\)
the only point to cover is the origin. For \(s>0\),
\Cref{lem:covering-balanced-bases,lem:covering-divisorial-bound}
give Laurent polynomials supported in \(MP\), with the orders of
vanishing required in \Cref{lem:covering-analytic-extraction}.
Apply that lemma with \(M/B=1/3\) and identify \(\Z^s\) with
\(\Lambda\). For \(Y=0\), translating \(\conv(A)\) by \(-a_0\) has
no effect on covering.
\end{proof}

\section{Computing a filtration}\label{sec:optimizer}

To apply \Cref{thm:covering}, we need the fibers of a minimizing
filtration. Approximating the minimum score alone may split a fiber
or merge two fibers, since even a small change in price can change
which functions are free. We use the fact that \Cref{thm:covering}
also holds when we require every function in a subspace \(Z\) to be free.
We enlarge \(Z\) until the filtration we compute and some minimizer
under this constraint have precisely the same free functions. They then
have the same fibers, and the identity in \Cref{thm:combined} holds for both.

\begin{theorem}[Approximating the minimum score]\label{thm:optimizer}
Under the hypotheses of \Cref{thm:combined}, one can compute a
filtration whose score is within \(\epsilon\) of the minimum in time
polynomial in the input length and in \(k,r,b,\max_g h_g,1/\epsilon\). Let \(Z=E_{\le0}\) for this filtration. If we require every function
in \(Z\) to be free, some minimizer has no other free functions. Differences of points in the same fiber span the common
kernel of the functions in \(E_{\le0}\).
\end{theorem}

We first show how to minimize the score approximately for a fixed \(Z\).

\begin{proposition}[Minimizing the score with prescribed free functions]\label[proposition]{prop:pinned-optimization}
Given a rational subspace $Z$ of linear functions and $0<\xi<1$, one can
compute a rational filtration in which every function in $Z$ is free
and the score is at most $\xi$ above the minimum under this constraint. The running
time and output encoding length are polynomial in the input length,
including the bit length of the given basis of $Z$, and in
$k,r,b,\max_j h_j,\xi^{-1}$.
\end{proposition}

\subsection{Representing prices by growth rates}
Even if we knew the optimal prices, we would still have to find
a basis of linear functions for which these prices minimize the
score. We optimize over the basis and the prices together by
representing prices as the rates at which a matrix stretches
linear functions. For a fixed \(q>1\), a price \(v\) corresponds
to a growth factor of \(q^v\) per step.
As in the optimization methods of B\"urgisser et al.~\cite{BFGOWW},
we update matrices by multiplying them by matrix exponentials.
The matrix \(g\) acts on linear functions and \(G\) on columns in \(Q\).
To choose the updates, we use a potential function \(\Phi\).
An optimal filtration
determines a direction in which the potential initially increases
at a rate of at most the minimum score. We nearly minimize this
rate at each step.
After \(N\) steps we use LLL on \(g\Z^r\) to
recover a basis and prices whose score is at most the final
potential divided by \(N\), up to a small error.

Recall that the score depends on the minimum total cost of
\(j\) independent columns for every \(j\). To account for all
\(j\) at once, we use the following coefficients of a determinant
for a matrix \(H\).
\[
 E_j(H):=[z^j]\det(I+zHH^*)=\|\textstyle\bigwedge^j H\|_F^2 .
\]
Here \(\bigwedge^j H\) is the matrix of \(j\times j\) minors of
\(H\), indexed by the sets of rows and columns. By Cauchy--Binet,
\(E_j(H)\) is the sum of the squared absolute values of these
minors. We compute these sums by univariate interpolation.

\paragraph{Normalization.}
To recover prices, we need to relate how much \(G\) stretches
a product \(xu\) to how much \(g\) stretches the linear function
\(x\) and \(G\) stretches the column \(u\). For \(E=(\Q^r)^*\),
multiplication defines a linear map \(\mathsf M:E\otimes_{\Q}Q\to Q\)
sending \(x\otimes u\) to \((x(a)u_a)_{a\in A}\). In standard
coordinates on \(E\) and any rational basis of each \(Q_a\),
\(\mathsf M\) has integer entries since the \(i\)th coordinate
function acts on \(Q_a\) by multiplication by \(a_i\in\Z\).
We clear denominators in each generator \(u_j\) of initial cost
\(h_j\) and each basis vector \(z_i\) of \(Z\). This takes polynomial
time and preserves \(Z\) and the span of the columns at each cost.
Linear functions with integer coefficients now produce integer
columns. In \Cref{sec:recover-prices} we use the fact that independent
integer columns span a parallelepiped of volume at least one.

We may assume \(r>0\), since otherwise there are no prices to choose.
To control the error from rounding, let \(\rho=1/m\), where
\(m=\lceil10(k+r+1)^2/\xi\rceil\). Rounding \(b\) and all initial costs
down to multiples of \(\rho\) changes each \(d_i\) by at most \(\rho\)
and the score by at most \(2k\rho\) for every filtration. We use the
rounded values of \(b\) and \(h_j\) until we recover the prices from the final matrices. Set
\[
 C=k+\lceil\max h_j\rceil,\qquad H_*=k(b+4r),\qquad
 \beta=m(H_*+1).
\]
Since columns of degree below \(k\) suffice, \(d_j\le C\).
All scores are at most \(H_*\), and \(\beta\) is an integer.

\paragraph{Potential.}
Start at \(g=I_r,G=I_k,l=0\). To represent \(jS-D_j\) in the
potential, we use \(R\) for the cutoff \(S\) and the squared minors
in \(E_j(G^{-1})\) for the minimum total cost \(D_j\) of \(j\)
independent columns. The factor \(\mathcal N\) penalizes growth of
the map \(\mathsf M\), the generators, and the vectors in \(Z\)
beyond the rates their prices allow.
\begin{align}
 \mathcal N &=
 1+\|G\mathsf M(g^{-1}\otimes G^{-1})\|_F^2+
 \sum_j q^{-2lh_j}\|Gu_j\|^2+\sum_i\|gz_i\|^2,
 \label{eq:opt-N}\\
 R&=q^{2mlb}(\det g)^{6m}
  \prod_{a=1}^{m}\det(I+q^{-2la/m}gg^*)^2,\label{eq:opt-R}\\
 W&=\mathcal N^{2m\beta}\sum_{j=0}^k R^j E_j(G^{-1})^m,
 \qquad \Phi=\frac{\log_q W}{2m}.
 \label{eq:opt-Phi}
\end{align}
Consider diagonal matrices \(g=\diag(q^{lv_i})\) and
\(G=\diag(q^{ld_j})\). Multiplying the \(j\)th basis vector of \(Q\)
by the \(i\)th linear function should raise its cost by at most \(v_i\).
Thus the \(h\)th basis vector can occur in the product with a nonzero
coefficient only if \(d_h\le d_j+v_i\). In
\(G\mathsf M(g^{-1}\otimes G^{-1})\) this coefficient is multiplied
by \(q^{l(d_h-d_j-v_i)}\). If this coefficient is nonzero and
\(d_h>d_j+v_i\), then \(\mathcal N\) grows exponentially with \(l\).

At the grid point
\(u=a/m\), the determinant in \(R\) is
\[
 \det(I+q^{-2lu}gg^*)=\prod_i(1+q^{2l(v_i-u)}).
\]
For large \(l\), the base-\(q\) logarithm of each factor divided
by \(2l\) is close to \((v_i-u)_+\). Averaging over the
grid points approximates the integral in \(v_i^2=2\int_0^1(v_i-u)_+\,du\).
Thus \(\log_q R/(2ml)\) approximates the cutoff \(S\).

To recover the minimum total cost \(D_j\), observe that
\(E_j(G^{-1})\) sums products of the squared diagonal entries
\(q^{-2ld_i}\) over all sets of \(j\) indices.
The largest product uses the \(j\) smallest
costs and equals \(q^{-2lD_j}\). Since the number of products is
independent of \(l\), \(\log_q E_j(G^{-1})/(2l)\) approaches \(-D_j\).
Combining this with the approximation to \(S\), we see that
\(\log_q(R^j E_j(G^{-1})^m)/(2ml)\) approximates \(jS-D_j\).
Taking the logarithm of the sum over \(j\) and dividing by \(2ml\)
therefore approximates the maximum in \Cref{eq:rank-integral}.
The term for \(j=0\) ensures
\(\Phi\ge\beta\log_q\mathcal N\).
To recover the prices after \(N\) steps, we need
\(\mathcal N_N\le q^{N\rho}\). We chose \(\beta\) so that this
follows from \(\Phi_N/N\le H_*+1\), since \(\beta\rho=H_*+1\).

The directions along which we rescale may change at every step.
We recover a basis and prices from the final matrix \(g\) alone,
so it suffices to bound the increase in \(\Phi\) at each step.
To do so, we express an optimal filtration in the current
coordinates given by \(g,G\).
It determines a direction in which the initial rate of increase
is at most the minimum score, regardless of the previous steps.
Consider steps
\begin{equation}\label{eq:opt-direction}
 (g,G,l)\mapsto(q^{sU}g,q^{sV}G,l+s),\quad
 0\preceq U\preceq I_r,\quad 0\preceq V\preceq CI_k,\quad 0\le s\le1.
\end{equation}
We call a pair \(U,V\) satisfying these inequalities an admissible
direction. Write \(\mathcal D(U,V)=\Phi'(0)\) for the derivative along
this direction, an affine function of \(U,V\).

\begin{lemma}[Comparison with an optimal filtration]\label[lemma]{lem:opt-comparison}
When \(g,G\) are real, the minimum of \(\mathcal D\) over real
admissible directions is at most \(F_*\), the minimum score for
the rounded values of \(b\) and \(h_j\) subject to keeping every function in \(Z\) free. With
\[
 B=b+5r,\qquad A=\beta(4C+4)+k(B+C),
\]
every admissible step satisfies \(|\Phi'|\le A\) and
\(0\le\Phi''\le 2m A^2\ln q\).
\end{lemma}
\begin{proof}
In eigenbases of \(U,V\), expand \(W\) as a sum of terms
\(c_\lambda q^{2m\lambda s}\) with \(c_\lambda\ge0\). The squared Frobenius norm of the map in \Cref{eq:opt-N} is
the sum of the squared absolute values of its entries. In \(R\),
expand each determinant by its nonnegative principal minors. The
\(E_j\) term uses \(G^{-1}q^{-sV}\), so a squared minor using
columns with eigenvalues \(\mu_1,\ldots,\mu_j\) is multiplied by
\(q^{-2s\sum_{i=1}^j\mu_i}\). Each \(\lambda\) is the slope of the base-\(q\) logarithm of a
nonzero term divided by \(2m\). We bound these slopes before taking
their weighted average.

Choose a filtration attaining \(F_*\). In orthonormal bases adapted
to the nested spaces \(g(E_{\le c})\) and \(G(Q_{\le c})\), take
\(U,V\) with eigenvalues \(v_i,d_j\), respectively. Multiplication
by a linear function whose price is \(v_i\) raises the cost by at most \(v_i\).
Thus \(G\mathsf M(g^{-1}\otimes G^{-1})\) maps
\(g(E_{\le v_i})\otimes G(Q_{\le d_j})\) into \(G(Q_{\le v_i+d_j})\).
An entry with input indices \(i,j\) and output index \(h\) can be
nonzero only if \(d_h\le v_i+d_j\). The update therefore multiplies
its squared modulus by \(q^{2s(d_h-v_i-d_j)}\le1\).
Since \(Gu_j\in G(Q_{\le h_j})\), the factor \(q^{-2lh_j}\)
offsets any growth of \(\|Gu_j\|^2\). The terms for the vectors \(z_i\) are constant
because \(z_i\in Z\) and all functions in \(Z\) are free.
The slopes of \(R\), normalized by \(2m\), are at most
\[
 b+3\sum_i v_i+\frac2m\sum_{a=1}^m\sum_i(v_i-a/m)_+
 \le S(v)
\]
since the right Riemann sum underestimates the integral of each
nonincreasing function \(u\mapsto(v_i-u)_+\). The slopes of \(E_j(G^{-1})^m\) are at most
\(-\sum_{i\le j}d_i=-D_j(v)\), so the corresponding terms in \(W\)
have slopes at most \(jS(v)-D_j(v)\le F_*\). The logarithmic derivative \(\Phi'\) is a weighted mean of the slopes.
When \(g\) and \(G\) are real, replacing each entry of \(U\) and
\(V\) by its complex conjugate leaves the derivative unchanged.
Since \(\mathcal D\) is affine, we can average each matrix with
its conjugate to get a real admissible direction with the same
derivative.

For any admissible direction, each term in the expansion of
\(\mathcal N\) has the form \(c q^{as}\) with \(|a|\le 4C+4\).
After division by \(2m\), the contribution of \(\mathcal N^{2m\beta}\)
to each slope \(\lambda\) is at most \(\beta(4C+4)\) in absolute value.
The factors \(R^j\) and \(E_j(G^{-1})^m\) contribute at most \(jB\)
and \(jC\) in absolute value, respectively. Thus \(|\lambda|\le A\).
The second derivative is \(2m\ln q\) times the weighted variance
of these slopes, so \(0\le\Phi''\le2mA^2\ln q\).
\end{proof}

\subsection{Bounding the growth of the potential}

We choose \(q\) close to one so that the initial derivative predicts
the increase in \(\Phi\) over a full step to within \(\rho\).
By \Cref{lem:opt-comparison} it suffices to choose a rational
\(q>1\) with \(mA^2\ln q\le\rho\). At each step we minimize
\(\mathcal D(U,V)\) over the admissible directions to within
\(\rho\) and take the step at \(s=1\). By Taylor's inequality,
\[
  \Phi_{l+1}-\Phi_l\le F_*+\rho+mA^2\ln q\le F_*+2\rho .
\]
Appendix~\ref{app:update} specifies \(q\) and shows how to update
\(g,G\) using rational multipliers whose bit lengths are bounded by
the same polynomial at every step.

After \(N\) steps, a growth factor of \(q^N\) corresponds to a price of one.
Choose \(N\) so that the initial potential per step and the error
from using an LLL basis are each at most \(\rho\). It suffices that
\begin{equation}\label{eq:opt-horizon}
 \Phi_0/N\le\rho,\qquad 2^{r^2}\le q^{N\rho}.
\end{equation}
Summing over \(N\) steps, we find \(\Phi_N/N\le F_*+3\rho\).
Since \(F_*\le H_*\) and \(3\rho\le1\), the right side is at
most \(H_*+1=\beta\rho\). Together with
\(\Phi\ge\beta\log_q\mathcal N\), this implies
\begin{equation}\label{eq:opt-terminal-potential}
 \Phi_N/N\le F_*+3\rho,\qquad \mathcal N_N\le q^{N\rho}.
\end{equation}

\subsection{Computing prices from a lattice basis}\label{sec:recover-prices}

We recover prices from the lengths of the basis vectors of \(g\Z^r\).
We have bounded how fast the potential grows and now use the final
potential to bound the score at these prices. Since the score is
the maximum of \(jS-D_j\) over \(j\), we need an upper bound on
the cutoff \(S\) and a lower bound on the minimum total cost \(D_j\)
of \(j\) independent columns. Both arguments use the fact that
independent integer vectors span a parallelepiped of volume at
least one, since some maximal minor is a nonzero integer.

\begin{lemma}[LLL and volumes]\label[lemma]{lem:lll-toolkit}
Let \(b_i=Aa_i\) be an LLL basis of \(A\Z^r\) for an invertible
matrix \(A\), with lengths \(l_i=\|b_i\|\). For every \(j\),
\(\prod_{i\le j}l_i^\downarrow\le
 2^{r^2}\prod_{i\le j}\sigma_i^\downarrow(A)\), where the lengths
and singular values are both in decreasing order.
\end{lemma}
\begin{proof}
Set aside the \(j\) longest basis vectors. The other \(r-j\) are
images under \(A\) of integer vectors spanning a parallelepiped
of volume at least one.
Multiplication by \(A\) scales that volume by at least the product
of its \(r-j\) smallest singular values. The product of the lengths
of the \(r-j\) shortest basis vectors is at least the volume of
the image, hence at least \(\prod_{i=j+1}^r\sigma_i^\downarrow(A)\).
Dividing the upper bound on \(\prod_i l_i\) in \Cref{ext:lll}
by this product of singular values proves the lemma, since
\(\abs{\det A}=\prod_i\sigma_i(A)\).
\end{proof}

\begin{proof}[Proof of \Cref{prop:pinned-optimization}]
Write \(g,G\) for the final matrices. Apply LLL to \(g\Z^r\) to get
a basis \(ga_i\), where the \(a_i\) form a basis of \(\Z^r\). Set
\[
 x_i=N^{-1}\log_q\|ga_i\|,\qquad
 s_i=N^{-1}\log_q\sigma_i(g),\qquad
 \Lambda=\frac{\log_q R}{2mN}.
\]
Since \(0\preceq U\preceq I_r\) in every step, \(0\le s_i\le1\)
and \(\|ga_i\|\ge 1\). By \Cref{lem:lll-toolkit,eq:opt-horizon},
\(x_i\le1+\rho\).

To keep every function in \(Z\) free, it suffices to make each
\(a_i\) used to express a basis vector \(z_j\) free.
We show that the corresponding
\(x_i\) are small. If \(z_j\) has a nonzero coefficient on \(a_i\),
replacing \(a_i\) by \(z_j\) leaves \(r\) independent integer vectors.
Their images under \(g\) span a parallelepiped of volume at least
\(\det g\). Since \(\|gz_j\|\le\sqrt{\mathcal N_N}\) by \Cref{eq:opt-N},
Hadamard's inequality and the LLL bound on the product of lengths imply
\[
 \det g\le\sqrt{\mathcal N_N}\prod_{h\ne i}\|ga_h\|
       \le 2^{r^2}\sqrt{\mathcal N_N}\,\frac{\det g}{\|ga_i\|}.
\]
Thus \(x_i\le2\rho\) by \Cref{eq:opt-horizon,eq:opt-terminal-potential}.
Round the \(x_i\) down to multiples of \(\rho\), replace each price
exceeding one by one, and set every rounded price of at most \(2\rho\)
to zero. All functions in \(Z\) are then free.
The prices \(v_i\) satisfy
\(x_i-3\rho\le v_i\le x_i\).

\paragraph{The cutoff.}
The sum of positive parts \(\sum_i(x_i-u)_+\) is the maximum over
\(j\ge0\) of \(\sum_{i\le j}x_i^\downarrow-ju\).
Taking base-\(q\) logarithms in \Cref{lem:lll-toolkit} and
dividing by \(N\), we find that the sum of the \(j\) largest
\(x_i\) is at most the sum of the \(j\) largest \(s_i\) plus
\(r^2/(N\log_2 q)\). By \eqref{eq:opt-horizon} this last term
is at most \(\rho\). Since \(v_i\le x_i\), it follows that
\[
 \sum_i(v_i-u)_+\le\sum_i(s_i-u)_++\rho.
\]
At \(u=0\) we get \(\sum_i v_i\le\sum_i s_i+\rho\). Integrating
over \([0,1]\) and using \(2\int_0^1(v_i-u)_+\,du=v_i^2\) yields
\(\sum_i v_i^2\le\sum_i s_i^2+2\rho\). In \Cref{eq:opt-R}
the determinant in the factor indexed by \(a\) is at least
\(q^{2N\sum_i(s_i-a/m)_+}\). The right Riemann sum for the
quadratic term falls short of the integral by at most \(2r/m\), so
\[
 S(v)\le b+\Psi(s)+5\rho\le\Lambda+(5+2r)\rho.
\]

\paragraph{The cost of independent columns.}
Choose \(j\) independent columns \(p_i\) of degree below \(k\) with
minimum total cost. Their costs \(c_i\) sum to \(D_j(v)\).
By \Cref{eq:opt-N}, a generator \(u_l\) satisfies
\(\|Gu_l\|\le\sqrt{\mathcal N_N}\,q^{Nh_l}\).
Each multiplication by \(a_s\) increases the norm after applying \(G\)
by a factor of at most \(\sqrt{\mathcal N_N}\|ga_s\|\), where
\(\|ga_s\|\le q^{N(v_s+3\rho)}\). With at most \(k-1\)
multiplications per column, we have
\[
 \|Gp_i\|\le\mathcal N_N^{k/2}q^{N(c_i+3k\rho)}.
\]
The columns \(p_i\) are integral because the generators and the
matrix of \(\mathsf M\) have integer entries and the linear functions
\(a_i\) have integer coefficients.
The norm of \(p_1\wedge\cdots\wedge p_j\) is the volume of the
parallelepiped they span, which is at least one.
Writing \(p_i=G^{-1}(Gp_i)\), we have
\[
 1\le\|p_1\wedge\cdots\wedge p_j\|
 \le\sqrt{E_j(G^{-1})}\prod_{i=1}^j\|Gp_i\|.
\]
Taking logarithms and using \(\mathcal N_N\le q^{N\rho}\), we find
\(\log_q E_j(G^{-1})/(2N)\ge-D_j(v)-4kj\rho\).
Using the \(j\)th summand in \Cref{eq:opt-Phi}, we obtain
\[
 jS(v)-D_j(v)\le \Phi_N/N+j(5+2r+4k)\rho .
\]
Maximizing over \(j\) and combining with \Cref{eq:opt-terminal-potential},
we obtain
\[
 F(v)-k(5+2r+4k)\rho\le \frac{\Phi_N}{N}
 \le F_*+3\rho.
\]
Restoring the original values of \(b\) and the initial costs
\(h_j\) changes each of \(F(v)\) and \(F_*\) by at most \(2k\rho\).
The total error is therefore at most
\([3+k(5+2r+4k)+4k]\rho<\xi\).
Appendix~\ref{app:update} bounds the bit complexity of the iteration
and the final price comparisons.
\end{proof}

\subsection{Identifying the free linear functions}

\begin{proof}[Proof of \Cref{thm:optimizer}]
By \Cref{eq:minimizer-gap}, if a function is free under the optimal
prices subject to the constraints on \(Z\), its price is small
in any sufficiently good approximation.
We use this fact to decide when we can stop enlarging \(Z\).
Set \(\tau=\epsilon/[4(r+1)(k+1)^2]\) and \(\xi=\tau^2/4\).
Start with \(Z=\{0\}\) and apply \Cref{prop:pinned-optimization}
to accuracy \(\xi\), requiring all functions in \(Z\) to be free.
Let \(v\) be the filtration returned. If \(E_{\le\tau}=Z\), return \(v\).
Otherwise set the prices of the functions in \(E_{\le\tau}\) to zero.
Replace \(Z\) by the space of all linear functions constant on each new fiber
and repeat.

Each repetition increases \(\dim Z\). We repeat only when
\(E_{\le\tau}\) strictly contains \(Z\), and once we make the
functions in \(E_{\le\tau}\) free, they are constant on each
new fiber.

Rounding the prices in \([0,\tau]\)
down to zero cannot increase the cutoff. It reduces the cost of each
column of degree below \(k\) by at most \(k\tau\). Summing the
possible decreases over the \(k\) costs \(d_j\) bounds the increase
in score by \(k^2\tau\). By \Cref{lem:free-fibers}, we can set the prices
of all linear functions that are constant on each fiber to zero
without increasing the score.
After at most \(r+1\) calls to
\Cref{prop:pinned-optimization}, the total error is at most
\((r+1)\xi+rk^2\tau<\epsilon\). Each new subspace consists of the linear functions that vanish on differences
of points in the same fiber. We compute it by Gaussian elimination over \(\Q\), using numbers
of bit length polynomial in the original input length.

At termination \(E_{\le0}=Z\) under \(v\). Let \(w\)
minimize the score subject to keeping every function in \(Z\) free.
Suppose some linear function outside \(Z\) were also free under \(w\).
Choose a basis \(x_1,\ldots,x_r\) adapted to both filtrations.
Then \(w_i=0\) for some \(x_i\notin Z\). Since \(E_{\le\tau}=Z\)
under \(v\), we have \(v_i>\tau\). By \Cref{eq:minimizer-gap}, the score of \(v\)
would exceed the minimum by more than \(\tau^2/2>\xi\).
Thus the functions that are free under \(w\) are precisely those in \(Z\). By \Cref{lem:free-fibers},
differences of points in the same fiber span the common kernel of
the functions in \(Z\).
\end{proof}

\begin{proof}[Proof of \Cref{thm:combined}]
By \Cref{thm:optimizer}, we can compute a filtration with score within
\(\epsilon\) of the minimum. If we require its free functions to remain
free, some minimizer \(w\) has no other free functions. Thus \(w\) induces
the same fibers, and \Cref{thm:covering} applies to \(w\).
By \Cref{thm:optimizer}, differences of points in the same fiber
span \(U\).
\end{proof}

\section{Finding a small set of points for interpolation}\label{sec:first}

So far we have assumed that the set \(A\) of points at which we
interpolate is given. We now choose \(Y\) so that we can enumerate
the integer points in \(YP\) and interpolate at those points.
Let \(P\subset\R^d\) be a bounded full-dimensional polytope
given as the projection of the feasible region of a linear program.
Let \(L'\) be the bit length of this linear program, including the
description of the projection. For \(z\in P\), write \(P[z]=(P-z)\cap(z-P)\) for the set of
displacements \(u\) such that both \(z+u\) and \(z-u\) lie in \(P\).

Besides keeping the list short, we need
to turn a point \(a\) with \(Ya\) integral into an integer point without
changing \(Ya\). For this we choose \(Y\) and a center \(z_0\) so
that every vector in \(\ker Y\) differs from an integer vector in
\(\ker Y\) by a displacement in \(\tfrac23 P[z_0]\).

\begin{lemma}[Integer points in \(YP\)]\label[lemma]{lem:first-projection}
In \(2^{O(d)}\poly(L')\) time we can either certify that \(P\) contains
an integer point or compute a nonzero matrix \(Y\in\Z^{r\times d}\) with
\(Y\Z^d=\Z^r\), the list \(\mathcal Z=YP\cap\Z^r\), and a point
\(z_0\in\operatorname{int}P\) such that, for
\(K=P[z_0]\),
\begin{equation}\label{eq:first-kernel-cover}
 \tfrac23(K\cap\ker Y)+(\Z^d\cap\ker Y)=\ker Y,
 \qquad \abs{\mathcal Z}=2^{O(d)}.
\end{equation}
The kernel of \(Y\) is spanned by integral vectors in \(2K\).
\end{lemma}

A \emph{lift} of \(y\in\R^r\) is a point \(a\) with \(Ya=y\).
An integral lift has integer coordinates. For any \(a\) with
\(Ya\in\Z^r\), we can choose an integer point
\(x\) with \(Yx=Ya\) because \(Y\Z^d=\Z^r\). Since \(x-a\in\ker Y\),
by \Cref{eq:first-kernel-cover} there is a vector \(k\in\Z^d\cap\ker Y\)
such that \(x-k\in a+2K/3\) and \(Y(x-k)=Ya\).

\paragraph{Why \(YK/8\) has few integer points.}
For a suitable center \(z_0\), we can cover \(P\) by \(2^{O(d)}\)
translates of \(K\). Their images under \(Y\) cover \(YP\).
Each translate of \(YK\) contains at most \(2^{O(d)}\) times as
many integer points as \(YK/8\) (Appendix~\ref{app:label-count}). The advantage of working in
\(YK/8\) is that each integer point there will have an integral
lift in \(K\).

Suppose we could interpolate at all integer points in \(K\),
starting with the constant polynomial \(1\) and setting \(b=2\). When all prices are one, each monomial
contributes at most \(2+4d\) to the score, and only \(2^{O(d)}\)
monomials have cost below this cutoff.
Apply \Cref{thm:combined} with error \(1/2\) and choose the rows
of \(Y\) to span the free functions, with \(Y\Z^d=\Z^r\).
We can then interpolate independently on each fiber.
Since differences of points in the same fiber lie in \(2K\),
\Cref{thm:combined} implies that every vector in \(\ker Y\) differs
from an integer vector in \(\ker Y\) by a vector in \(2K/3\).
Thus every integer point in \(YK/8\) has an integral lift in
\(K/8+2K/3\subset K\).
Distinct points in \(YK/8\cap\Z^r\) correspond to distinct fibers.
On each fiber the constant polynomial contributes at least two to
the score. Since these contributions add, \(YK/8\) has at most
\(2^{O(d)}\) integer points.
There may be too many integer points in \(K\) to list. We therefore
start with the origin and add points in \(K\) whenever \(YK/8\)
contains too many integer points.

\begin{lemma}[Geometric operations]\label[lemma]{lem:geometry}
In \(2^{O(d)}\poly(L')\) time we can find \(z_0\in\operatorname{int}P\)
with \(\vol(K)\ge c^d\vol(P)\) for an absolute \(c>0\).
Suppose \(Y\Z^d=\Z^r\) and the first equality in
\eqref{eq:first-kernel-cover} holds. Given an integer \(M\ge1\) with
\(M=2^{O(d)}\), we can perform the following in the same time.
\begin{enumerate}
\item If \(YK/8\) contains at least \(M\) integer points, return
\(M\) distinct such points and an integral lift of each in \(K\).
\item Otherwise, list all points of \(\mathcal Z=YP\cap\Z^r\).
There are at most \(2^{O(d)}\) of them.
\end{enumerate}
\end{lemma}
Appendix~\ref{sec:center} proves the lemma using sparsification, enumeration
and a volume comparison.

\begin{proof}[Proof of \Cref{lem:first-projection}]
Choose the center by \Cref{lem:geometry}. Start with \(A=\{0\}\).
For each finite set \(A\subseteq K\cap\Z^d\), interpolate scalar values
on \(A\), starting with the constant polynomial \(1\),
\(h_1=0\) and \(b=2\).
Evaluating the score with all prices equal to one, we find
\begin{equation}\label{eq:first-U}
 f_A:=\min F_A\le U:=(2+4d)\binom{5d+2}{d},\qquad M:=U+1.
\end{equation}
Indeed, when all prices are one the cutoff is \(2+4d\), and the number of
monomials below the cutoff is at most \(\binom{5d+2}{d}\).

Apply \Cref{thm:combined} with error \(\eps=1/(8M^2)\).
Let \(v\) be the filtration returned by the algorithm. Choose \(Y\)
with rows spanning the functions that are free under \(v\) and \(Y\Z^d=\Z^r\).
Differences of points in the same fiber span \(\ker Y\) and lie in
\(2K\). By \Cref{thm:combined}, lattice translates of one third of
the convex hull of these differences cover \(\ker Y\). Hence
\[
 \tfrac23(K\cap\ker Y)+(\Z^d\cap\ker Y)=\ker Y.
\]
If \(Y=0\), then \(\ker Y=\R^d\), so \(z_0+2K/3\subseteq P\)
contains an integer point, certifying feasibility.

Otherwise, we use \Cref{ext:lp} to recompute \(Y\) from a basis
of differences spanning its kernel, preserving \(Y\Z^d=\Z^r\).
If \Cref{lem:geometry} applied to \(Y,M\)
lists all integer points in \(YP\), return
\(Y,\mathcal Z,z_0\). Otherwise add the \(M\) integral lifts in \(K\)
to \(A\) to obtain \(A'\), and repeat.

To bound the number of rounds, we show that adding the \(M\)
lifts raises the minimum score by more than \(1/(4M^2)\).
Since the lifts have distinct images under \(Y\), some linear
combination \(\ell\) of its rows takes distinct values on all
of them. Indeed, each pair of lifts rules out only a hyperplane
of coefficients.

Let \(w\) minimize the score on \(A'\) and compare \(v,w\) in a
basis adapted to both. If \(\|v-w\|_2\le1/M\), then \(\ell\),
which is free under \(v\), has price at most \(1/M\) under \(w\).
The powers \(1,\ell,\ldots,\ell^{M-1}\) give linearly independent
columns, each of cost less than one. Since the cutoff is at least two, each
contributes more than one, contradicting \(F_{A'}(w)\le U<M\).
Thus \(\|v-w\|_2>1/M\). Adding points cannot decrease the dimension of
the space of evaluations at any cost limit, so \(F_A(w)\le F_{A'}(w)=f_{A'}\).
By strong convexity \eqref{eq:strong-convexity} for \(A\) and
\(F_A(v)\le f_A+\eps\),
\[
 f_{A'}-f_A
 \ge\tfrac12\|v-w\|_2^2-\eps
 >\frac1{4M^2}.
\]
Since \(f_A\le U\), we enlarge \(A\) at most \(4UM^2\) times.
Thus \(A\) contains at most \(1+4UM^3=2^{O(d)}\) points.
The points in \(A\) lie in a box of polynomial bit length. Thus
the differences used to compute \(Y\) and the entries of \(Y\)
also have polynomial bit length. The initial cost is zero and
\(1/\epsilon=2^{O(d)}\), so \Cref{thm:combined,lem:geometry} bound the total time by
\(2^{O(d)}\poly(L')\).
\end{proof}

\section{The recursive algorithm}\label{sec:algorithm}

At each node we can choose \(Y\) and list the points of
\(\mathcal Z=YP\cap\Z^r\) from scratch in \(2^{O(d)}\poly(L')\) time
(\Cref{lem:first-projection}). If we created a separate subproblem
for each integer point \(z\) in \(YP\), the number of nodes could
grow by a factor of \(2^{O(d)}\) at
each level. We use the relations inherited from the parent to
rule out some points, then apply \Cref{thm:combined} to the
remaining points to group them into branches and divide the budget.

To apply \Cref{lem:first-projection} at each node, we first choose
coordinates in which the projected feasible region has full dimension
and the lattice is \(\Z^d\). We keep the original inequalities and
continuous variables, restricting
all variables to the box in \Cref{ext:box}. In each call we check
whether the LP relaxation is feasible. If it is, we find the affine
hull of its feasible region by identifying the inequalities that
always hold with equality. We then test whether the
projection of this affine hull onto the integer variables contains an
integer point. If either test fails, the branch is infeasible. Otherwise, we use
\Cref{ext:lp} to parametrize the integer points in the projected
affine hull. In these coordinates the projected
feasible region \(P\subset\R^d\) has dimension \(d\) and the lattice
is \(\Z^d\). If \(d=0\), the projection consists of the unique
point in the projected affine hull, which we have already verified
is integral. The branch is therefore feasible.
Let \(n\ge1\) be the number of integer variables in the original problem. We count the
nodes here and bound coefficient sizes in \Cref{sec:implementation}.

\subsection{The state at a node}

At the prices inherited from the parent, we want the score on the
points of \(\mathcal Z\) used for branching to be at most the node's budget
(\Cref{sec:group-branches}). To prove this, we keep track of how
multiplication by a linear function changes the value of a polynomial
at a feasible integer point. We need this information only for
products whose cost stays below the cutoff.

\begin{definition}[State at a node]\label[definition]{def:state}
For a feasible region \(P\subset\R^d\), the state consists of the
following rational data.
\begin{enumerate}
\item A basis of linear functions \(p_i\) on \(\R^d\) with prices \(a_i\in[0,1]\),
a parameter \(b\ge1\), and a cutoff \(S=b+\Psi(a)\).
\item A space \(H\) with basis vectors \(f_j\) and corresponding
initial costs \(0\le h_j<S\). The vector \(e=f_1\)
represents the constant polynomial \(1\) and has \(h_1=0\).
For any real \(s\), let \(H_{<s}\) be the span of the basis vectors
with costs below \(s\), and \(H_{\le s}\) the span using costs
at most \(s\). The budget at the node is
\begin{equation}\label{eq:state-budget}
 L_H=\sum_j(S-h_j).
\end{equation}
\item For each linear function \(p\) in the chosen basis, writing \(q\) for its price,
a linear map
\(M_p:H_{<S-q}\to H\) that sends \(H_{\le s}\) into
\(H_{\le s+q}\) for \(s<S-q\).
\end{enumerate}
For every \(x\in P\cap\Z^d\), there must be a functional
\(\xi\in H^*\) satisfying
\begin{equation}\label{eq:evaluation}
 \xi(e)=1,\qquad \xi(M_pf)=p(x)\xi(f)
 \quad(f\in H_{<S-q}).
\end{equation}
For a linear combination of the \(p_i\), take the same linear
combination of the maps \(M_{p_i}\) on their common domain.
The constant term of an affine function acts by scalar multiplication.
\end{definition}

The maps \(M_p\) need not commute.
For example, \(M_{p_1}M_{p_2}f\) and \(M_{p_2}M_{p_1}f\) may be
different vectors in \(H\). Whenever both are defined, they still
evaluate to \(p_1(x)p_2(x)\xi(f)\) at every feasible integer point
\(x\) by \Cref{eq:evaluation}. When we reconstruct the maps in
Appendix~\ref{app:rebuild}, we can therefore represent the two
products by different linear combinations of the basis vectors.

In dimension \(d\) we use \(b(d)=3d\). At the root we assign
a price of one to each coordinate function, making the cutoff \(S_0=7d\).
We take the monomials of degree below \(S_0\) as a basis of \(H\),
with each monomial's degree as its initial cost. We use ordinary
multiplication whenever the result has degree below \(S_0\), so
evaluation at an integer point satisfies \Cref{eq:evaluation}.
For \(d\ge1\), the budget is
\begin{equation}\label{eq:root-budget}
 L_0=\sum_{q=0}^{S_0-1}(S_0-q)\binom{d+q-1}{d-1}
   =\binom{8d}{d+1}=2^{O(d)}.
\end{equation}

\paragraph{One recursive call.}
\begin{enumerate}
\item Use \Cref{lem:first-projection} to find \(Y\) and \(\mathcal Z\)
or to certify feasibility.
\item Discard each \(z\in\mathcal Z\) for which \(Yx=z\) contradicts
\Cref{eq:evaluation}. If none remain, return infeasible.
\item Use \Cref{thm:combined} to approximately minimize the score
on the remaining points. Choose the rows of \(V\) to span the free
linear functions. If \(V=0\), return feasible.
\item For each distinct value \(u=Vz\) on the remaining points,
recurse with the added equations \(VYx=u\). Return feasible if
and only if some branch is feasible.
\end{enumerate}

\subsection{Grouping points into branches}\label{sec:group-branches}

We first determine what \Cref{eq:evaluation} implies when \(Yx=z\).
Fixing \(z\in\mathcal Z\) fixes the value of every linear function
in the row space of \(Y\).
Choose a basis adapted to the parent's filtration that contains
a basis \(y_i\) of the row space of \(Y\). Write \(a_Y\) for the prices of the
\(y_i\) and \(a_C\) for the prices of the remaining linear functions in the basis.
Each \(y_i\) is a linear combination of the rows of \(Y\).
Write \(y_i(z)\) for the same linear combination of the coordinates of \(z\).

If \(Yx=z\), then \(y_i(x)=y_i(z)\), so evaluation at \(x\)
must vanish on \(M_{y_i}f_j-y_i(z)f_j\). We take the quotient
\begin{equation}\label{eq:label-quotient}
 Q_z=H\big/\Span\{M_{y_i}f_j-y_i(z)f_j:
               h_j+a_{Y,i}<S\}.
\end{equation}
Discard \(z\) if the image of \(e\) in \(Q_z\) is zero. For any
\(x\in P\cap\Z^d\) with \(Yx=z\), the functional in \Cref{eq:evaluation}
vanishes on the relations in \Cref{eq:label-quotient} but sends
\(e\) to one. Thus we never discard \(Yx\) for a feasible
integer point \(x\). If no points remain, the node is infeasible.

Let \(\iota:H\to Q=\bigoplus_z Q_z\) send a vector to its image
in each remaining quotient. The generators \(g_j=\iota(f_j)\) have
initial costs \(h_j\), and their components span each \(Q_z\).
Apply \Cref{thm:combined} to the remaining points \(z\) with
\[
 b_Q=b+\Psi(a_C),\qquad\eps=1/2.
\]
We include \(\Psi(a_C)\) in \(b_Q\) because we are changing the
prices only on the row space of \(Y\). At the inherited prices
\(a_Y\), the cutoff is still \(b_Q+\Psi(a_Y)=S\).
To bound the score at these prices by \(L_H\), it suffices to
show that each column of cost at most \(c<S\) comes from a vector
in \(H_{\le c}\), that is, \(Q_{\le c}\subseteq\iota(H_{\le c})\).
For every \(f\) in the domain
of \(M_{y_i}\), we have by \Cref{eq:label-quotient}
\[
       y_i\,\iota(f)=\iota(M_{y_i}f).
\]
For a column of cost at most \(c\), replace its factors one at a time
by their maps on \(H\). Each map increases the cost by at most the
price of the factor, so every map is defined when applied and the
final vector lies in \(H_{\le c}\).
Integrating the dimensions up to \(S\) bounds the score at these
prices by \(\sum_j(S-h_j)=L_H\). The filtration \(v\) returned by
\Cref{thm:combined} satisfies
\begin{equation}\label{eq:second-budget}
 S_v=b+\Psi(a_C)+\Psi(v),\qquad
 F(v)\le L_H+\tfrac12.
\end{equation}

Choose \(V\in\Z^{\ell\times r}\) with rows spanning the functions that are
free under \(v\) and \(V\Z^r=\Z^\ell\).
If \(V=0\), \Cref{thm:combined} guarantees that every translate
of one third of the convex hull of the remaining points contains an
integer point. Since this hull lies in \(YP\), the same holds for
\(YP/3\). To leave room for a correction in
\(2K/3\), use the translate by \(2Yz_0/3\). Thus for some \(p\in P\)
the point \(a=(p+2z_0)/3\) has \(Ya\in\Z^r\).
By \Cref{eq:first-kernel-cover}, we can move \(a\) within
its fiber to an integer point in
\[
    a+2K/3=p/3+2(z_0+K)/3\subseteq P.
\]
This integer point certifies feasibility.

If \(V\ne0\), branch on
\begin{equation}\label{eq:child-flat}
 VYx=u
\end{equation}
for each distinct \(u=Vz\) on the remaining points.
Every integer point of \(P\) lies in one of these branches.
For each branch let \(Q_u=\bigoplus_{z:Vz=u}Q_z\) and let \(F_u\)
be the score on \(Q_u\) with cutoff \(S_v\). By \Cref{lem:free-fibers},
we can interpolate independently on the fibers of \(V\). Thus
\begin{equation}\label{eq:fiber-charges}
 F(v)=\sum_u F_u,
 \qquad F_u\ge S_v.
\end{equation}
The image of \(e\) contributes \(S_v\) to the score \(F_u\) of
every branch, including those we later discard.

\subsection{Passing a state to a child}\label{sec:pass-state}

Express the equations along the path to the child in the original
coordinates and add them to the LP. Discard the branch if the LP
is infeasible or if the affine hull of its projection onto the
integer variables contains no integer point.
Otherwise we choose coordinates for the child and report feasibility
if its dimension is zero.

If the child still has positive dimension, we need a cutoff small
enough both to use the parent's maps and to keep the child's budget
at most \(F_u\). We consider two bases. The parent's basis has
cutoff \(S\). To construct the second basis, choose a basis
\(x_1,\ldots,x_r\) adapted to \(v\) and replace each \(y_i\) by \(x_i\circ Y\),
assigning it a price of \(v_i\). The other functions and prices stay unchanged.
The new cutoff \(S_v\) can exceed \(S\) even if the score falls,
since the independent columns can also become more expensive.
We use the basis with the smaller cutoff, breaking ties arbitrarily.
If the child's affine hull is \(a+W\), restrict the chosen functions to \(W\) and
keep an independent spanning subset. Dropping functions cannot increase
\(\Psi\), so the remaining prices \(a'\) satisfy
\begin{equation}\label{eq:raw-cutoff}
 S':=b(d)+\Psi(a')\le\min(S,S_v).
\end{equation}

Since \(S'\le S\), the parent's maps are defined on the products
we need. Whichever basis we choose, we select columns using the
same prices \(v\) that we used to compute \(F_u\). This lets us
compare the child's budget with \(F_u\) at each cost limit.

Restrict the columns \(x^\alpha g_j\) of cost below \(S'\) to \(Q_u\).
This preserves relations on the branch. For instance, if every
remaining \(z\) with \(Vz=u\) satisfies \(z_i\in\{0,1\}\), then \(z_i^2\) and
\(z_i\) act identically on \(Q_u\).
Start with the image of \(e\) and take a column whenever it increases
the span, in order of increasing cost. The cost of each selected
column becomes its initial cost in the child's state.
Use all \(x_i\) of positive price to build the columns, even if
the restrictions of the \(x_i\circ Y\) to the child's affine hull
are linearly dependent. We can omit free factors because they act by scalars on
this fiber. Only the functions we keep in the child's basis must
be linearly independent on \(W\).

For each \(x_i\circ Y\) in the chosen basis, the map on \(Q_u\)
multiplies the component in \(Q_z\) by \(x_i(z)\).
Multiplying a column of cost \(s<S'-v_i\) by \(x_i\) produces
a column of cost \(s+v_i<S'\). Since we selected columns in
order of increasing cost, this column lies in the span of the
selected columns of cost at most \(s+v_i\).

We can also use the parent's maps even when the prices have changed.
For a linear function \(p\) in the parent's basis whose price is \(q\),
we apply \(M_p\) to \(f_j\) alone, leaving the factor \(x^\alpha\)
and its cost \(v\cdot\alpha\) unchanged.
Write \(\iota_u(f)\) for the \(Q_u\)-component of
\(\iota(f)\). Define the map for \(p\)
on each selected column of cost below \(S'-q\) by
\begin{equation}\label{eq:old-row-passage}
 x^\alpha g_j\longmapsto
 x^\alpha\iota_u(M_pf_j).
\end{equation}
We can apply \(M_p\) to \(f_j\) since \(h_j+q<S'\le S\).
In the parent's basis, \(M_pf_j\) uses only vectors with costs
at most \(h_j+q\). Thus the image in \Cref{eq:old-row-passage}
lies in the span of columns of cost at most the input cost plus \(q\),
still below \(S'\).
Since the selected columns are independent, the map extends
linearly to their span.
If a linear function \(p\) restricts to \(p'+c\) in child coordinates,
use \(M_p-cI\) as the map for \(p'\) on its domain.

For a feasible integer point \(x\) in this branch, let \(z=Yx\). Then
evaluation on \(H\) induces a linear functional on the summand
\(Q_z\) of \(Q_u\). Apply it to the \(Q_z\) components of the selected columns.
This functional sends the image of \(e\) to one and satisfies
\Cref{eq:evaluation} both for multiplication by \(x_i(z)\) on \(Q_z\) and for
the maps in \Cref{eq:old-row-passage}.

Let \(H'\) be the space we have constructed for the child.
We first bound its budget \(L_{H'}\) with \(b\) still set to the
parent's value \(3d\). The score \(F_u\) is the integral up to
\(S_v\) of the dimension of the span of the columns of cost at most
\(c\) on the branch. For \(c<S'\), this dimension equals the number
of columns we selected up to cost \(c\), so integrating up to \(S'\)
gives \(L_{H'}\). Since \(S'\le S_v\) by \Cref{eq:raw-cutoff}
and the selected columns are independent in \(Q_u\),
\begin{equation}\label{eq:raw-budget}
 L_{H'}\le F_u,\qquad
 \dim H'\le\dim Q_u.
\end{equation}

\subsection{Bounding the number of branches}\label{sec:truncate}

So far the budget of each child is at most the score on its branch.
To bound the number of branches, we need to set aside at least
one unit of the budget for each child. We do this by lowering the cutoff as the dimension drops.

Suppose the child's dimension is \(d'>0\). Reducing \(b\) from
\(3d\) to \(3d'\) lowers the cutoff \(S'\) by
\(\Delta=3(d-d')\ge3\). Keep the basis vectors with costs below
\(S_c=S'-\Delta\). For each function \(p\) whose price is \(q\), restrict
\(M_p\) to the span of the basis vectors with costs below \(S_c-q\).
Their images lie in the space we keep, so the evaluation at each
integer point of the child remains valid.
We keep \(e\) because \(h_1=0<S_c\).

Each vector below the new cutoff now contributes \(\Delta\) less to the budget.
The discarded vectors contributed a nonnegative amount, so
\begin{equation}\label{eq:plain-truncation}
       L_{\rm child}+\Delta\dim H_{\rm child}\le L_{H'}.
\end{equation}
Lowering the cutoff saves at least three units per remaining basis
vector. We need only one unit of the budget to count each child, leaving the rest
to control the bit lengths in \Cref{sec:implementation}.
We can therefore construct the child's state by any procedure
that discards only infeasible branches and on each remaining
branch returns a state with \(b=3d'\) that
admits an evaluation at every
feasible integer point and satisfies
\begin{equation}\label{eq:child-promise}
 \boxed{\displaystyle L_{\rm child}+\dim H_{\rm child}\le L_{H'}.}
\end{equation}
Every surviving branch satisfies \(L_{\rm child}+1\le F_u\)
because \(H_{\rm child}\) contains \(e\ne0\) and hence has dimension
at least one.
We assign a budget of zero to every child that terminates before
we construct its state, including every child with \(d'=0\).
Since \(F_u\ge S_v\ge1\), these children also satisfy
\(L_{\rm child}+1\le F_u\).

\begin{theorem}[Size of the search tree]\label{thm:tree}
Suppose the procedure for constructing the child's state with \(b=3d'\) satisfies
\Cref{eq:child-promise} and preserves feasible integer points.
The recursion decides feasibility in a tree of at most
\(1+2L_0\) nodes, where \(L_0=\binom{8d_0}{d_0+1}\) and \(d_0\ge1\)
is the dimension at the root.
\end{theorem}
\begin{proof}
Let a node split into \(c\ge1\) branches. By
\Cref{eq:second-budget,eq:fiber-charges,eq:raw-budget},
\[
   \sum_u L_{\rm child,u}+c\le F(v)\le L_H+\tfrac12,
   \qquad
   \sum_u L_{\rm child,u}+\tfrac c2\le L_H .
\]
By the second inequality, every child's budget is at most its
parent's and hence at most \(L_0\).
Every split reduces dimension, so the tree is finite. When we sum
the second inequality over internal nodes, their budgets cancel except
at the root. Leaf budgets are nonnegative, leaving at most \(L_0\)
for the contribution of \(1/2\) per edge. Thus the tree has at most
\(2L_0\) edges.

If \(x\) is a feasible integer point, the LP relaxation is feasible
and \(x\) lies in the projected affine hull. By \Cref{eq:evaluation},
the image of \(e\) in \(Q_{Yx}\) is nonzero. If we
branch, the point belongs to a branch of smaller dimension, and
the child's state still admits evaluation at that point.

Conversely, consider a node where we report feasibility without
branching. If \(d=0\), the projection consists of a single
integer point. In positive dimension either \Cref{lem:first-projection}
certifies feasibility or \(V=0\), in which case feasibility follows
from \Cref{eq:first-kernel-cover} and the covering by translates of
\(YP/3\). Induction on dimension proves correctness.
\end{proof}

\section{Bit complexity}\label{sec:implementation}

We have bounded the number of nodes in the search tree. To bound
the work at each node, we also need to control the bit lengths of
the coefficients. For example, if the bit length of a coefficient grows by
a factor of \(2^n\) at each of \(n\) levels, it grows by a factor of
\(2^{n^2}\) over the whole path. We control the coefficients both
in the equations defining the affine subspace of a branch and in
the state.

Appendix~\ref{app:charts} shows how to recompute coordinates for each
affine subspace from the original system. In these coordinates, integer
points of the feasible region satisfy
\(\|x\|_\infty\le X\) for an integer \(X\) with \(\log(2X)=\poly(L)\).
Using this bound on \(x\), Appendix~\ref{app:rebuild} shows how
to rebuild each state with an encoding length independent of the bit
lengths in the previous state. Here \(d\) is the child's dimension and \(L_H\) is the
budget before reconstruction.

\begin{theorem}[Reconstructing the state]\label{thm:reset}
Consider a state in dimension \(d\ge1\) with \(3(d+1)\le b\le 3n\).
Suppose every feasible integer point \(x\) satisfies
\(\|x\|_\infty\le X\), where \(X\ge1\) is an integer.
In time polynomial in the encoding length of this state and in
\(n,\lceil L_H\rceil,\log(2X)\), we can certify infeasibility or produce a
state with \(b=3d\) satisfying
\[
      L_{\rm new}+\dim H_{\rm new}\le L_H.
\]
The encoding length of the new state is polynomial in
\(n,\lceil L_H\rceil,\log(2X)\) alone. For each feasible integer
point there is a functional satisfying \Cref{eq:evaluation} in this state.
\end{theorem}

When the dimension drops, \(b\) decreases by at least three.
Rounding the linear functions and their prices
(Appendix~\ref{app:round-prices}) increases \(\Psi\) by at most one,
so the cutoff falls by at least two. For \(j=\dim H_{\rm new}\)
basis vectors, this saves at least \(2j\) units of budget.
Reconstructing the relations among products increases the budget
by at most \(j\) (\Cref{eq:reset-budget}).
The budget therefore decreases by at least \(j\),
as required by \Cref{eq:child-promise}.

\begin{proof}[Proof of \Cref{thm:main}]
If the projected affine hull at the root is a single point, we
test whether that point is integral. Otherwise, to bound the work
at each node, we first bound the dimensions of the spaces on which
we minimize the score. At the start of each call,
\(\dim H\le L_0\). At the root this follows from
\Cref{eq:root-budget}. At a child it follows from
\(\dim H_{\rm child}\le L_{H'}-L_{\rm child}\le L_0+1/2-3\),
since \(h_1=0\) and the child's cutoff is at least three.
Each \(Q_z\) is a quotient of \(H\), so \(\dim Q\le|\mathcal Z|L_0
=2^{O(n)}\). Before reconstruction, the child's basis consists of
independent columns in \(Q_u\), and its budget is at most
\(F_u\le L_0+1/2\).
By \Cref{thm:reset}, each reconstructed state uses
\(2^{O(n)}\poly(L)\) bits. We compute a score within half a unit of
the minimum on the remaining points, and all cutoffs are \(O(n)\).
The coordinate changes and linear algebra take polynomial time in
the sizes of the LP and the spaces we construct. Thus by
\Cref{thm:combined,lem:first-projection} each node takes
\(2^{O(n)}\poly(L)\) bit operations. With at most \(1+2L_0\)
nodes by \Cref{thm:tree}, the total is \(2^{O(n)}\poly(L)\)
bit operations.

Once we know that a solution exists, we can find one by bisecting
the interval for each integer variable in turn, keeping a
feasible half until only one integer remains. We then solve an LP
for the continuous variables.

Given a feasible solution, we test whether the objective is unbounded
by solving the LP relaxation of the original problem~\cite[Theorem~4.30]{CCZ}.
If the LP optimum is finite, we use binary search between the
value of our solution and the LP optimum, as in the pure integer
case~\cite[Corollary~6.7.11]{GLS}. At each midpoint \(\gamma\) we
test feasibility with the additional inequality
\(w^\top x+d^\top y\ge\gamma\)~\cite[proof of Corollary~14.1a]{Schrijver}.
We keep the upper half if the test succeeds and the lower half otherwise.

To see when to stop, let \(v(x)\) be the optimal value over \(y\)
for a fixed feasible \(x\in\Z^n\). After clearing denominators in
the constraints and the objective, apply Cramer's rule to an optimal
basic solution of the LP in standard form. Changing \(x\) affects
only the right-hand sides and the constant term of the objective,
so the denominator of \(v(x)\) is at most \(D=2^{\poly(L)}\)
independently of \(x\). Distinct values of \(v(x)\) differ by at least
\(1/D^2\). Since the LP optimum bounds \(v(x)\) from above,
\(v(x)\) attains a maximum \(v^*\).

After polynomially many bisections the interval \([\ell,u]\) has
length less than \(1/D^2\). Since the lower endpoint is feasible,
we now recover a solution \((x,y)\) with \(w^\top x+d^\top y\ge\ell\).
Then \(\ell\le v(x)\le v^*\le u\), so \(v(x)=v^*\). With \(x\)
fixed, we optimize over \(y\) to attain the maximum. The search
requires only polynomially many feasibility tests, each with \(n\)
integer variables.
\end{proof}

\appendix

\section{Implementing the matrix iteration}\label{app:update}
Each step of the iteration in \Cref{sec:optimizer} optimizes over a pair
of directions and uses them to compute matrices that multiply \(g\) and
\(G\). These matrices must be rational, and the bit lengths of
their entries must be bounded independently of \(g\) and \(G\).

Set \(Q_0=\lceil 100m^2 A^2/\rho\rceil\) and \(q=(1+1/Q_0)^m\).
Then
\[
 m/(Q_0+1)\le\ln q\le \rho/(100mA^2).
\]
In particular \(mA^2\ln q\le\rho\) and \(C\ln q\le1\).
All powers of \(q\) with exponent in \(m^{-1}\Z\) are rational.

\paragraph{Computing the derivative.}
For integer \(l\), the expression \(W\) is rational. Set \(z=s\ln q\)
in \Cref{eq:opt-direction}. To compute the constant and linear terms
of \(W\) in \(z\), replace \(g,G\) by \((I+zU)g,(I+zV)G\)
and \(q^{l\alpha}\) by \(q^{l\alpha}(1+z\alpha)\).
Dividing the coefficient of \(z\) in \(W\) by \(2mW(0)\)
yields \(\mathcal D(U,V)\), since the two
factors of \(\ln q\) cancel. To compute all \(E_j(G^{-1})\), interpolate the polynomial
\(\det(I+tG^{-1}(G^{-1})^*)\) from its values at \(t=0,\ldots,k\).
Since \(\mathcal D\) is affine, evaluating \(\mathcal D(U,CV_0)\)
at zero and on a basis of pairs of symmetric matrices determines
the coefficients in
\[
 \mathcal D(U,CV_0)=a+\tr(H_1U)+\tr(H_2V_0),\qquad 0\preceq U,V_0\preceq I .
\]
For each unit vector \(v\), \Cref{lem:opt-comparison} implies
\(\abs{v^\top H_1v}=\abs{\mathcal D(vv^\top,0)-\mathcal D(0,0)}\le2A\).
Similarly, setting \(U=0\) and \(V_0=vv^\top\) bounds the operator
norm of \(H_2\) by \(2A\). To keep the bit lengths in the semidefinite
program independent of earlier updates, round the entries of
\(H_1,H_2\) to the nearest multiples of a power of two, preserving
symmetry. Use the largest such step size that guarantees
an error of at most \(\rho/[20(r+k)^2]\) per entry. Rounding changes
the objective by at most \(\rho/10\) over the feasible set.

\paragraph{From a direction to an update.}
Minimize the sum of the traces with rounded coefficients to error
\(\rho/4\) by \Cref{ext:sdp}.
The feasible set of block matrices \(\diag(U,I-U,V_0,I-V_0)\succeq0\)
contains a ball of radius \(1/4\) and lies in a ball of radius
\(r+k+1\). Both balls are centered at \(I/2\) in the affine space
of these matrices and use the Frobenius norm.
Even for rational \(U,V_0\), the matrices \(q^U\) and \(q^{CV_0}\)
need not be rational. We therefore multiply \(g\) and \(G\) on
the left by rational matrices of the form
\(I+(q^c-1)Z\), with \((Z,c)=(U,1)\) for \(g\) and \((V_0,C)\) for
\(G\). These are admissible steps since
\[
 I+(q^c-1)Z=q^{cZ'},\qquad
 Z\preceq Z'\preceq I,\qquad Z'\preceq2Z .
\]
Indeed, on an eigenvector of \(Z\) with eigenvalue \(\lambda\),
the eigenvalue of \(Z'\) is \(\ln(1+\lambda(e^x-1))/x\), where
\(x=c\ln q\le1\). Concavity of the logarithm bounds it below by
\(\lambda\), and \(e^x-1\le2x\) bounds it above by \(2\lambda\).

It remains to check how much replacing \(Z\) by \(Z'\) can
increase the derivative. For a rounded coefficient \(H=H_+-H_-\)
with positive and negative
parts, \(\tr(HZ)\) exceeds its minimum \(-\tr(H_-)\) by
\(\tr(H_+Z)+\tr(H_-(I-Z))\). Since \(Z'\preceq2Z\) and
\(I-Z'\preceq I-Z\), the first term at most doubles and the
second cannot increase. The derivative in this direction is within
\(2(\rho/4)+2(\rho/10)<\rho\) of optimal. Increment \(l\) by one.
Taylor's inequality and \Cref{lem:opt-comparison} give
\(\Phi_{l+1}-\Phi_l\le F_*+2\rho\).

\paragraph{Number of steps and bit lengths.}
Since \(m\rho=1\), the first inequality in \eqref{eq:opt-horizon}
is equivalent to \(q^{2N}\ge W_0\). The bit length of \(W_0\) is polynomial since
the powers and matrix dimensions in \Cref{eq:opt-N,eq:opt-R,eq:opt-Phi}
are polynomial in the parameters of \Cref{prop:pinned-optimization}.
The lower bound on \(\ln q\) makes the least \(N\) satisfying both
inequalities in \Cref{eq:opt-horizon} polynomial in those parameters.
We test the inequalities by rational comparisons. Rounding the
input to the semidefinite program keeps the bit length of each
matrix \(I+(q^c-1)Z\) polynomial. With a common denominator for
the entries of each matrix, the denominator of the product has bit
length at most the sum of the individual bit lengths. Each matrix has
operator norm at most \(q^c\), so after \(N\) steps each numerator
has absolute value at most the product of the denominators times
\(q^{cN}\). Computing the inverses, determinants, interpolants
and powers takes a polynomial number of bit operations.
To compute the final prices, compare \(\|ga_i\|^2\) with
\(q^{2Na/m}\) for \(a=0,\ldots,m+1\). The exponents in these
comparisons are polynomially bounded because \(N\) is.

\section{Finding a center and enumerating integer points}\label{sec:center}

We prove \Cref{lem:geometry} by giving implementations of the lattice
operations, constructing \(z_0\), and showing how to list integer
points in the image under \(Y\) and find integral lifts.

\paragraph{Geometric operations.}
For a full-dimensional polytope \(P\subset\R^d\) given by projecting
a system of linear inequalities, we find inner and outer balls by LP.
Maximize \(\epsilon\) subject to \(a_0\pm\epsilon e_i\in P\) for all
\(i\), using a separate copy of the variables eliminated by projection
for each point. The convex hull of the points \(a_0\pm\epsilon e_i\)
contains \(a_0+(\epsilon/d)[-1,1]^d\).
Optimizing each coordinate in both directions gives an enclosing box
and hence an outer radius. If the body is symmetric about the origin,
we can center both balls there. We also test membership by LP. To compute
\(\|x\|_B\), minimize \(t\ge0\) subject to \(x\in tB\), multiplying
the right-hand sides of the inequalities defining \(B\) by \(t\).

To list \(P\cap(a+\Gamma)\) for rational \(a\), enumerate points
of \(\Gamma\) in \(P-a\) by \Cref{ext:dk} with tolerance equal to
the inner radius \(\epsilon/d\). Test membership in \(P-a\) by LP and add \(a\) to
the points we keep. This takes \((1+G(P,\Gamma))2^{O(d)}\poly(L')\) time.

When a translate of \(B\) contains too many lattice points to list,
we pass to a sublattice. Both in constructing the center and in
finding an integer solution to \(Yx=z\) inside \(K\), we can afford to increase
the distance to the nearest lattice point by \(1/8\) in the norm
of \(B\).
For \(B=-B\), \Cref{ext:dk,ext:count} give a sublattice
\(\Gamma'\subseteq\Gamma\) with
\begin{equation}\label{eq:sparsify}
 d_B(\Gamma',x)\le d_B(\Gamma,x)+1/8,\qquad
 G(B,\Gamma')\le17^d G(B/8,\Gamma')=2^{O(d)}.
\end{equation}
Thus one can list the points of \(B\) in any rational translate of \(\Gamma'\) in
\(2^{O(d)}\poly(L')\) time.

\subsection{A center with polynomial bit length}\label{app:center-grid}
To bound the number of integer points in \(YP\), we cover \(P\)
by translates of \(P[z]\). Our upper bound on the number of
translates is proportional to \(\vol(P)/\vol(P[z])\)
(\Cref{app:label-count}), so we seek a center \(z\) for which
\(P[z]\) has large volume. To compare centers without computing
these volumes, we approximate each volume by the determinant of
a lattice. We adapt
Dadush's doubling construction~\cite[Theorem~22]{DadushCenter}
to keep the centers on a fixed grid.
Translate an interior rational point to zero and choose \(r,R\)
of polynomial bit length with \(rQ\subseteq P\subseteq RQ\),
\(Q=[-1,1]^d\).
For symmetric \(E\supseteq(r/2)Q\), rounding each coordinate to
the nearest multiple of \(r/8\) moves a point by a vector in
\((r/16)Q\subseteq E/8\). By \Cref{eq:sparsify}, passing from
\((r/8)\Z^d\) to a sublattice \(\Gamma_E\) increases the distance
to the nearest lattice point by at most another \(1/8\) in the
norm of \(E\). Thus \(\Gamma_E+E/4=\R^d\) and
\(G(E,\Gamma_E)=2^{O(d)}\).
Each translate of \(E\) contains between one and \(C^d\) points of
\(\Gamma_E\) for an absolute \(C\). The average of
\(\abs{(x+E)\cap\Gamma_E}\) over \(x\) in a fundamental cell of
\(\Gamma_E\) is \(\vol(E)/\det\Gamma_E\), so
\[
      C^{-d}\vol(E)\le\det\Gamma_E\le\vol(E).
\]
We can thus compare volumes to within a factor of \(C^d\) using \(\det\Gamma_E\).

We start with the box \(rQ\) and double it until it contains \(P\).
At each stage, for \(D_i=P\cap 2^i rQ\), we maintain \(x\in D_i\) with
\(D_i[x]\supseteq(r/2)Q\) and \(\vol(D_i[x])\ge c^d\vol(D_i)\),
where \(c=1/(8C)\). At \(i=0\), the origin serves as the center.
To find the next center, let \(D=D_{i+1}\) and \(E=D[x]\).
Since \(D/2\subseteq D_i\), we have \(\vol(E)\ge(c/2)^d\vol(D)\).
We can therefore list \(\Gamma_E\cap D\) in \(2^{O(d)}\poly(L')\)
time. Indeed, \(E\subseteq D-x\) implies
\[
 N(D,E)\le\vol(D+E/2)/\vol(E/2)\le (6/c)^d,\quad
 G(D,\Gamma_E)\le N(D,E)G(E,\Gamma_E)=2^{O(d)}.
\]
We seek the next center among the midpoints \(z=y/2\) for
\(y\in\Gamma_E\cap D\). Taking the midpoint with the origin
ensures that \(D[z]\supseteq D[0]/2\supseteq(r/2)Q\), since
\(D[(a+b)/2]\supseteq D[a]/2\) for \(a,b\in D\) by convexity.
We can therefore construct \(\Gamma_{D[z]}\) for each midpoint
and choose \(z\) maximizing \(\det\Gamma_{D[z]}\).

By \Cref{ext:count}, there is an \(a\in D\) with
\(\vol(D[a])\ge2^{-d}\vol(D)\). Since \(\Gamma_E+E/4=\R^d\), there is
\(y\in\Gamma_E\) with \(e=y-(a+x)/2\in E/4\). Since \(2e\in D[x]\),
\(y\) is the midpoint of two points in \(D\), namely \(a\) and \(x+2e\).
Thus \(y\) belongs to the set \(\Gamma_E\cap D\) that we enumerate.
Taking midpoints again with \(0\in D\) yields
\(D[y/2]\supseteq D[y]/2\supseteq D[a]/4\).
The center \(z\) maximizing \(\det\Gamma_{D[z]}\) therefore satisfies
\(\vol(D[z])\ge(8C)^{-d}\vol(D)\). Every new center lies in
\((r/16)\Z^d\cap RQ\), so its bit length remains polynomial throughout the
\(O(1+\log(R/r))\) steps. Describing \(D\) and its symmetric
parts requires only a constant number of copies of the original
linear program and box constraints.

\subsection{Listing integer points and finding integral lifts}\label{app:label-count}
We seek up to \(M\) distinct integer points in \(YK/8\).
To avoid listing a much larger set, we start with a power of two
\(\rho\) small enough that
\(\rho YK\cap\Z^r=\{0\}\). Using bounds on the coordinates of
points in \(YK\), we can choose \(\rho\le1/8\) of polynomial bit length.
Double \(\rho\) until it reaches \(1/8\) or until we find \(M\)
points. If the previous count was below \(M\), then by
\Cref{ext:count},
\[
 G(2\rho YK,\Z^r)\le5^r\abs{\rho YK\cap\Z^r}<5^rM.
\]
Thus each enumeration lists at most \(2^{O(d)}\) points, and there are
polynomially many scales.

If we find \(M\) points, we need an integral lift in \(K\) for
each of them. For each such \(z\), solve \(Ya=z\) with \(a\in K/8\)
by linear programming. Since \(Y\Z^d=\Z^r\), we can also find
\(b\in\Z^d\) with \(Yb=z\) by \Cref{ext:lp}.
To obtain an integral lift in \(K\), add a correction in \(\ker Y\)
to \(a\). With \(B=K\cap\ker Y\), \Cref{eq:first-kernel-cover} shows
that the coset \((b-a)+(\Z^d\cap\ker Y)\) meets \(2B/3\).
If \(\ker Y\) is nonzero, use a basis of \(\Z^d\cap\ker Y\) as
coordinates. In these coordinates \(B\) has dimension \(\dim\ker Y\).
We use the sparsification algorithm in \Cref{ext:dk} to find a
sublattice \(\Gamma'\) of \(\Z^d\cap\ker Y\) satisfying
\Cref{eq:sparsify}. Thus \((b-a)+\Gamma'\) meets
\((2/3+1/8)B\subseteq7B/8\). Enumerate the points of this translate in
\(7B/8\) and add any one of them to \(a\). The sum is an integer
point in \(K\) with image \(z\). If the kernel is trivial, \(Ya=Yb\) implies \(a=b\).

If we find fewer than \(M\) points in \(YK/8\), we can list all
the integer points in \(YP\). Indeed, by \Cref{ext:count},
\(G(YK,\Z^r)\le17^rM\). Since \(K\subseteq P-z_0\),
\[
 N(P,K)\le\frac{\vol(P+K/2)}{\vol(K/2)}
    \le 3^d\frac{\vol(P)}{\vol(K)}\le (3/c)^d.
\]
Cover \(P\) by \(N(P,K)\) translates of \(K\). Their images under
\(Y\) are translates of \(YK\) that cover \(YP\). Hence
\(G(YP,\Z^r)\le N(P,K)G(YK,\Z^r)=2^{O(d)}\), and we can enumerate
\(\mathcal Z=YP\cap\Z^r\) directly.

\section{Integer coordinates for the branches}\label{app:charts}

We want the bit lengths of the equations for a branch to depend only
on the original input. We show that the affine subspace \(VYx=u\)
within the current affine hull can be written as \(a+W\), where
\(a\) and a basis of \(W\) have polynomial bit length.

In the original coordinates, \(P\) lies in the box fixed at the root.
Since \(K\subseteq P-z_0\), this box also bounds the coordinates
of vectors in \(2K\) and points in \(P+2K/3\) up to a constant
factor. The integer vectors in \(2K\) spanning \(\ker Y\) thus have
polynomial bit length. Every \(z\in\mathcal Z\) has a real lift
in \(P\). By \Cref{eq:first-kernel-cover} we can move this lift
within its fiber by a vector in \(2K/3\) to obtain an integral lift
in \(P+2K/3\), also of polynomial bit length.

Recall from \Cref{sec:group-branches} that we keep a candidate
\(z\in\mathcal Z\) if the image of \(e\) in \(Q_z\) is nonzero.
By \Cref{thm:combined}, the differences \(z-z'\) between remaining
candidates with \(Vz=Vz'\) span \(\ker V\). For each such pair, choose integral lifts
in \(P+2K/3\) and take their difference. Under \(Y\) these
differences map to a spanning set of \(\ker V\), so together with
the vectors spanning \(\ker Y\) they span \(W=\ker(VY)\) in the
current coordinates. For \(a\), take an integral
lift in \(P+2K/3\) of any remaining \(z\) with \(Vz=u\). All these
vectors have polynomial bit length in the original coordinates.

We need the lifts only to bound the bit lengths. To compute
equations for \(a+W\), we apply Gaussian elimination to the
equations of the branch in the original coordinates.
The reduced coefficients are
ratios of minors formed from \(a\) and the integer vectors spanning
\(W\), so their bit lengths are polynomial in the original input length.
Impose these equations on the original linear program and recompute
the affine hull and its integer lattice. By \Cref{ext:lp} the new
integer coordinates have polynomial bit length, with
\(\|x\|_\infty\le X\) and \(\log(2X)=\poly(L)\).

In the parent's coordinates, row reduction on the vectors spanning
\(\ker Y\) similarly yields equations of polynomial bit length.
By \Cref{ext:lp} we can choose \(Y\) of polynomial bit length with
this kernel and \(Y\Z^d=\Z^r\). Applying \(Y\) to the integral
lifts shows that every \(z\in\mathcal Z\) also has polynomial bit length.

\section{Reconstructing a state with coefficients of bounded bit length}\label{app:rebuild}

To construct the multiplication maps \(M_p\) for the new state
in \Cref{thm:reset}, we need to find linear relations among
products of linear functions that hold at every integer point of
\(P\) without knowing any of these points.
We first choose a new basis of linear functions with integer
coefficients of bounded bit length.

At an integer point of \(P\), we approximate the value of a product by
evaluating a linear combination of the original basis vectors with costs below
a chosen threshold. The error decreases as the threshold increases relative
to the cost of the product. For a list of products, the values at
an integer point form an integer vector. After scaling each entry
according to the cost of its product, we show that the vector lies
close to a subspace for each threshold. We use these distances
to define a norm in which the original integer vector is short.
Using LLL, we find a subspace containing all such vectors.
Any linear relation among the coordinates on this subspace holds
at every integer point of \(P\).
To bound how many products we keep and how much they contribute
to the budget, we form a matrix from the integer basis vectors
selected by LLL. Their distances to the subspaces bound the minors
from above, while every nonzero minor has absolute value at least one.

\subsection{Rounding the linear functions and their prices}\label{app:round-prices}

To approximate products by omitting terms of high cost, we want
each new linear function to have small components in directions
whose prices exceed its own. Before applying LLL we multiply
each component whose price is \(a\) by \(2^{Ta}\). If the scaled vector has
length at most \(2^{Tc}\), the original component has length at
most \(2^{-T(a-c)}\), which is small for \(a>c\) and large \(T\).

Let \(m=100(n+1)\). Round each price \(a_i\) up to the nearest
multiple of \(1/m\), denoted by \(a_i^+=\lceil ma_i\rceil/m\).
Keep \(S\) and all initial costs fixed.
After rounding, each map \(M_{p_i}\) still satisfies \Cref{eq:evaluation}
on \(H_{<S-a_i^+}\subseteq H_{<S-a_i}\). To control the rounding error for every
list of products we test, we use upper bounds \(N_*\) on the number
of products and \(J\) on the number of factors in each product. Set
\[
 K=\lceil L_H\rceil,\qquad N_*=1+(d+1)K,\qquad
 J=7mn,\qquad C=(2^{d^2}(d+1)^2\lceil X\rceil)^J .
\]
Choose a multiple \(T\) of \(m\) that is polynomial in
\(n,K,\log(2X)\) and satisfies
\begin{equation}\label{eq:reset-T}
 T\ge100(n+1)^2,\qquad
 2^T\ge N_*\,2^{N_*}R_*,\qquad R_*=C N_*(J+1).
\end{equation}
To choose \(T\), round the larger of \(100(n+1)^2\) and the bit length
of \(N_*\,2^{N_*}R_*\) up to a multiple of \(m\).

For each rounded price \(a\), let \(E_{<a}\) be the span of the
functions with rounded prices less than \(a\). Let \(\Pi_a\) be the
orthogonal projector onto \(E_{\le a}\cap E_{<a}^\perp\), and set
\(A=\sum_a2^{Ta}\Pi_a\).
The projectors are rational.
Apply LLL to \(A\Z^d\) to find short vectors \(Az_i\), where
the \(z_i\) form a unimodular integral basis. For
\(w_i=T^{-1}\log_2\|Az_i\|\), let
\(c_i=\min\{1,\max\{1/m,\lceil mw_i\rceil/m\}\}\).
We require each price to be at least \(1/m\) so that a product
of cost below \(7n\) contains at most \(7mn=J\) factors.
We can compute \(c_i\) by
testing \(\|Az_i\|^2\) against powers of two. By \Cref{lem:lll-toolkit},
\[
 \sum_{i\le j}w_i^\downarrow
 \le\sum_{i\le j}(a^+)_i^\downarrow+d^2/T.
\]
For \(j=1\) we have \(w_i\le1+d^2/T\). Since \(c_i=1\) whenever
\(w_i>1\), we have \(w_i\le c_i+d^2/T\) in all cases.
Since \(A\succeq I\), we have \(w_i\ge0\), hence \(c_i\le w_i+1/m\).
Also \(a_i^+\le a_i+1/m\). Taking the maximum of the prefix sums
after subtracting \(ju\) amounts to summing the positive parts,
as in \Cref{sec:optimizer}. Allowing for the errors in rounding
\(a_i\) to \(a_i^+\) and \(w_i\) to \(c_i\), we have
\begin{equation}\label{eq:reset-row-norm}
 \|Az_i\|\le2^{Tc_i+d^2},\qquad
 \sum_i(c_i-u)_+\le\sum_i(a_i-u)_++d^2/T+2d/m.
\end{equation}
For the linear term of \(\Psi\), take the
inequality for the sums of positive parts at \(u=0\). For the quadratic
term, integrate the same inequality over \([0,1]\). Adding the two
inequalities, we obtain
\[
 \Psi(c)\le\Psi(a)+5(d^2/T+2d/m)\le\Psi(a)+1 .
\]
Since \(b\ge3(d+1)\), replacing \(b\) by \(3d\) lowers the cutoff by
at least three before rounding. Rounding increases \(\Psi\) by at
most one, so the cutoff falls by at least two.
\begin{equation}\label{eq:reset-slack}
       S_c=3d+\Psi(c)\le S-2 .
\end{equation}

\subsection{Expanding products by cost}

We approximate a product at every feasible integer point by keeping
only terms whose costs fall below a chosen threshold. Expanding
the product could produce exponentially many terms, so we group
terms of equal cost as we multiply. We apply the maps in the order
in which the factors appear because the maps need not commute.
The empty product is \(1\), and the cost of a product is the sum of
the prices of its factors.

For each new linear function \(z\), write
\[
 z=\sum_a z^{(a)},\qquad z^{(a)}=\Pi_a z.
\]
The component \(z^{(a)}\) lies in \(E_{\le a}\) for the original
functions with their rounded prices.
Define \(M_{z^{(a)}}\) by linearity on \(H_{<S-a}\). It raises costs
by at most \(a\).
Expand a product \(\omega=z_{i_1}\cdots z_{i_k}\) in these
components and collect the terms for which the prices \(a\) of
the components sum to \(s\). Compute one vector for
each \(s\) in
\[
 {\cal S}=\{0,1/m,\ldots,(p-1)/m\},\qquad p=\lceil mS\rceil\le J
\]
by the recurrence
\begin{equation}\label{eq:reset-group-recurrence}
 v_{1,0}=e,\qquad v_{1,s}=0\ (s\ne0),\qquad
 v_{\omega z,s}=\sum_a M_{z^{(a)}}v_{\omega,s-a},
\end{equation}
with \(v_{\omega,s-a}=0\) when \(s-a\notin\mathcal S\).
Inductively \(v_{\omega,s}\in H_{\le s}\). Every map in the recurrence
is applied within its domain, since \(s<S\) implies
\(s-a<S-a\).

Let \(\xi\) represent evaluation at \(x\in P\cap\Z^d\) in the original
state. Then \(\xi(v_{\omega,s})\) is the sum of the terms in the expansion
of \(\omega(x)\) whose cost is \(s\).
Every prefix of a term with \(s<S\) also has a sum of prices below
\(S\), since the original prices are nonnegative.

Consider a product \(\omega\) of length at most \(J\) whose cost is \(u<S_c\).
From \Cref{eq:reset-row-norm},
\[
 \|z_i^{(a)}\|
 \le 2^{-Ta}\|Az_i\|
 \le 2^{T(c_i-a)+d^2}.
\]
For \(\|x\|_\infty\le X\), this bounds \(|z_i^{(a)}(x)|\) by
the same expression times \(\sqrt d\,X\). When we sum the terms with
\(s<h\) for \(h\in\{0,1/m,\ldots,p/m\}\), every
omitted term has sum of prices at least \(h\). Each function has at most \(d\)
nonzero components \(z^{(a)}\) because each occurs at a price
\(a\) where the dimension of \(E_{\le a}\) increases. Summing over at most \(d^J\)
terms yields
\begin{equation}\label{eq:reset-group-bounds}
 \left|\omega(x)-\xi\left(\sum_{s<h}v_{\omega,s}\right)\right|
 \le C\,2^{T(u-h)} .
\end{equation}
Subtracting \(\xi(v_{\omega,s})\) for each \(s<h\) removes exactly
the terms of cost below \(h\) from the expansion of \(\omega(x)\).
The remaining products involve only the numbers \(z_i^{(a)}(x)\),
so the error is independent of the norm of \(\xi\).

\subsection{How much the selected products contribute to the budget}\label{app:select-products}

Take a list of \(N\le N_*\) products \(\omega_j\) of lengths at most
\(J\) and costs \(u_j<S_c\). By \Cref{eq:reset-group-bounds},
dividing each \(\omega_j(x)\) by \(2^{Tu_j}\) makes the error
at threshold \(h\) at most \(C2^{-Th}\) in every coordinate.
We therefore set \(D=\diag(2^{Tu_j})\).
For each \(h\in\{0,1/m,\ldots,p/m\}\), define
\[
 V_h=\left\{D^{-1}\left(\lambda\left(\sum_{s<h}v_{\omega_j,s}\right)\right)_{j=1}^N
                    :\lambda\in H^*\right\}\subseteq\R^N .
\]
We take \(\lambda\) in the real dual to use orthogonal projection.
Each sum evaluated by \(\lambda\) belongs to \(H_{<h}\), so
\(\dim V_h\le\dim H_{<h}\).

We will bound a determinant by bounding each singular value
separately. By varying \(h\), we can choose a subspace \(V_h\)
of dimension less than \(l\) to bound the \(l\)th singular value.
We therefore define a norm that weights the distance
from \(D^{-1}y\) to \(V_h\) by \(2^{Th}\), using the scale in
\Cref{eq:reset-group-bounds}.
\begin{equation}\label{eq:tuple-norm}
 \|y\|_*^2=\sum_{h=0,1/m,\ldots,p/m}
       2^{2Th}\operatorname{dist}(D^{-1}y,V_h)^2.
\end{equation}
The term for \(h=0\) is \(\|D^{-1}y\|^2\), so the quadratic
form is positive definite.
The Gram matrix is rational because the orthogonal projectors
onto the \(V_h\) are rational. For an integer point \(x\in P\),
the tuple \(y=(\omega_j(x))_j\) is integral, and by \Cref{eq:reset-group-bounds}
\(\|y\|_*\le C\sqrt{N(p+1)}\le R_*\).

Run LLL on \(\Z^N\) in this norm. Write \(b_i\) for the basis vectors
and \(b_i^*\) for their Gram--Schmidt vectors. Let \(i\) be the
largest index with \(\|b_i^*\|_*\le R_*\). Keep \(b_1,\ldots,b_i\)
and let \(U\) be their span. If no such index exists, take \(U=\{0\}\).
For every integer point \(x\in P\), the vector
\((\omega_j(x))_{j=1}^N\) lies in \(U\). Indeed, if \(b_j\) is
the last basis vector with a nonzero coefficient in a lattice
vector, the lattice vector has norm at least \(\|b_j^*\|_*\).
By \Cref{ext:lll} the vectors we keep have norm at most
\(2^{N_*}R_*\). Any linear relation among the coordinates on \(U\)
holds at every feasible integer point. To bound the budget of the
products we keep, we claim that any set \(I\) of \(j\) coordinate
functions that are linearly independent on \(U\) satisfies
\begin{equation}\label{eq:reset-budget}
     \sum_{i\in I}(S_c-u_i)+j\le L_H .
\end{equation}

To prove the claim, choose \(j\) vectors from \(b_1,\ldots,b_i\)
whose restrictions to \(I\) are linearly independent. Let \(M\)
be the \(N\times j\) matrix with these vectors as columns. Let \(\bar h_l\)
be the \(l\)th smallest initial cost in the original state, extending
the list with copies of \(S\) if necessary. Set \(h=\lceil m\bar h_l\rceil/m\). Since \(s\) is a multiple of
\(1/m\), \(s<h\) implies \(s<\bar h_l\). At most \(l-1\) basis vectors of \(H\) have cost below \(\bar h_l\),
so \(\dim V_h\le\dim H_{<\bar h_l}<l\).
Project the columns of \(D^{-1}M\) onto \(V_h\) and restrict to
the rows \(I\). This approximates \((D^{-1}M)_I\) by a matrix of
rank below \(l\). Since \(h\ge\bar h_l\) and restricting to \(I\)
cannot increase distances, \Cref{eq:tuple-norm} bounds the error
in Frobenius norm by \(\sqrt{j}\,2^{N_*}R_*\,2^{-T\bar h_l}\).
By \Cref{ext:sv} this also bounds the \(l\)th singular value of \((D^{-1}M)_I\).
The determinant \(\det M_I\) is a nonzero integer. Multiplying the
inequalities for the singular values for \(l=1,\ldots,j\) and
restoring the factors \(2^{Tu_i}\), we obtain
\[
 1\le|\det M_I|\le
  2^{T(\sum_{i\in I}u_i-\sum_{l\le j}\bar h_l)}
      \bigl(\sqrt{j}\,2^{N_*}R_*\bigr)^j.
\]
By \Cref{eq:reset-T}, \(\sqrt j\,2^{N_*}R_*\le 2^T\), so
\(\sum_{i\in I}u_i\ge\sum_{l\le j}\bar h_l-j\).
Since \(S-S_c\ge2\), lowering the cutoff saves at least \(2j\)
over the \(j\) indices. Of these \(2j\) units, \(j\) offset the
error in the lower bound on \(\sum_{i\in I}u_i\) and \(j\) remain
for the term \(+j\) in \Cref{eq:reset-budget}. Hence
\(\sum_{i\in I}(S_c-u_i)+j\le\sum_{l\le j}(S-\bar h_l)\le L_H\).

Applying \Cref{eq:reset-budget} to a basis of coordinate functions,
we find \(\dim U\le K\).
When the list includes the empty product \(1\), place it first.
If the first coordinate vanishes on \(U\), the branch is infeasible,
since this coordinate must equal one at every integer point of \(P\).
Otherwise, greedily choose independent coordinate functions on \(U\)
in increasing order of cost. On \(U\), each coordinate is a linear
combination of the chosen coordinates of no greater cost. In particular,
the same relation holds among the products at every integer point of \(P\).

\subsection{Testing products in order of cost}\label{app:word-test}

To test a list of products \(\omega_1,\ldots,\omega_N\), we use
Appendix~\ref{app:select-products} to find a subspace \(U\)
containing \((\omega_1(x),\ldots,\omega_N(x))\) for every integer
point \(x\) in \(P\).
There can be too many products to test at once. We extend only
the products we keep, which limits each test to at most \(K\)
old products and \(dK\) new ones.
To represent multiplication by \(z_i\) in the new state, we need to
express each product \(\omega z_i\) using products of cost at most
\(u+c_i\), where \(u\) is the cost of \(\omega\). We therefore test
\(\omega z_i\) as soon as the cost limit reaches \(u+c_i\).
\begin{enumerate}
 \item Test the list consisting only of \(1\). If its coordinate
 vanishes on \(U\), return infeasible. Otherwise keep \(1\).
 \item Process the remaining costs \(r/m<S_c\) in increasing order.
 Start with the products kept at the previous test. For each such
 \(\omega\), add every \(\omega z_i\) whose cost is \(r/m\).
 Test the list and return infeasible if the first coordinate vanishes
 on \(U\). Otherwise choose a basis of coordinate functions as above.
 Keep the corresponding products and express all other products on
 the list in terms of them.
 \item Use one basis vector for each product kept at the last test,
 with initial cost equal to the cost of the product. The vector for
 \(1\) comes first. Let \(H_{\rm new}\) be their rational span.
\end{enumerate}
There are at most \(\lceil mS_c\rceil\le J\) tests, each on at most
\(N_*\) products.

A discarded product cannot reappear because we add a product only
at its own cost. Thus if \(\omega\) is in the final basis and costs \(u\),
we kept it at every test from \(u\) onward. For \(u+c_i<S_c\), the
test at \(u+c_i\) included \(\omega z_i\). Express \(\omega z_i\)
in the basis chosen at that test and substitute through each later
change of basis. The final expression defines \(M^{\rm new}_{z_i}\omega\).
No substitution increases cost, so the map is defined on
\(H_{{\rm new},<S_c-c_i}\) and increases costs by at most \(c_i\).

For \(x\in P\cap\Z^d\), define the new functional on each product
\(\omega\) in the final basis by
\[
 \xi_{\rm new}(\omega)=\omega(x).
\]
Every substitution preserves the value at \(x\), so
\[
 \xi_{\rm new}(e)=1,\qquad
 \xi_{\rm new}(M^{\rm new}_{z_i}\omega)
  =z_i(x)\xi_{\rm new}(\omega).
\]
By linearity, \Cref{eq:evaluation} holds throughout the domain of each map.

Apply \Cref{eq:reset-budget} to the coordinate basis selected in the
last test. The left side is \(L_{\rm new}+\dim H_{\rm new}\), giving
the inequality in \Cref{thm:reset}.

\subsection{Bit length of the new state}

Since \(m\mid T\), all powers of two have integer exponents.
Only comparisons involve the original costs and \(S\).
In \eqref{eq:reset-group-recurrence} we use a common denominator
for the maps of the \(z^{(a)}\). Each product has at most \(J\)
factors, and adding \(N\) numerators requires at most
\(\lceil\log_2 N\rceil\) extra bits. Grouping by total price leaves
polynomially many vectors, so the recurrence, projections and LLL
take time polynomial in the length of the original state and in
\(n,K,\log(2X)\).

The new functions satisfy \(\|z_i\|\le2^{T+d^2}\) by
\Cref{eq:reset-row-norm}. The term \(h=0\) of \Cref{eq:tuple-norm}
bounds the Euclidean lengths of the integer vectors we keep by
\(B_*=2^{7nT+N_*}R_*\). To express a discarded product in terms
of the \(q\le K\) products we keep, restrict their coordinate
functions to \(q\) of the selected integer vectors on which they
are independent. By Cramer's rule the coefficients have a common
denominator and \(O(q\log(2qB_*))\) bits per entry. We compose
at most \(J+1\) changes of basis. The bit lengths add, with
\(O(\log(2K))\) extra bits per factor since each matrix entry is
a sum of at most \(K\) products. The new state thus has bit length polynomial in
\(n,K,\log(2X)\).

\section{Integer feasibility with a strong separation oracle}\label{app:oracle}

Given a rational point \(y\), a \emph{strong separation oracle} for
a convex set either confirms membership or returns a rational linear
function whose value at \(y\) exceeds its value everywhere on the set
\cite[Definition~2.5.2]{DadushThesis}.

\begin{theorem}\label{thm:oracle}
Let \(C\subseteq R B_2^n\) be compact and convex. Given a rational
\(R\ge1\) and a strong separation oracle for \(C\), we can
deterministically find a point in \(C\cap\Z^n\) or certify that
none exists using \(2^{O(n)}\poly(L)\) arithmetic operations and
oracle calls. Here \(L\) includes the bit length of
\(R\). We assume that the bit length of each
oracle response is polynomial in that of the query.
\end{theorem}

\begin{proof}
We adapt the algorithm of \Cref{sec:first} to work with two polytopes.
We compute \(Y\) for the smaller polytope to leave room to move
to an integer point inside the feasible region. To include \(Yx\)
for every feasible integer point \(x\), we enumerate the integer
points in the image of the larger polytope.

\paragraph{Preprocessing.}
At each node apply Dadush's algorithm~\cite[Lemma~7.2.1]{DadushThesis}
to \(C\), \(\Z^n\), and the affine space of the branch in the original
coordinates (\(\R^n\) at the root). In \(2^{O(n)}\poly(L')\) time it
certifies infeasibility or restricts this space to an affine subspace
containing all feasible integer points of the branch. If only one
point remains, test it directly. Otherwise, preprocessing supplies
an integer vector \(p\) and a lattice basis \(b_1,\ldots,b_d\).
The new coordinates \(x\in\R^d\) represent the point
\(p+\sum_i x_i b_i\). In these coordinates the feasible region
\(P\subset\R^d\) has nonempty interior. Dadush's algorithm also
returns an ellipsoid from which we compute two concentric rational
boxes of polynomial bit length, one inside \(P\) and one containing \(P\).

\paragraph{Approximating \(P\) by polytopes.}
Given these boxes, the construction in \Cref{app:center-grid} needs
only membership tests in translates and reflections of \(P\) and
their intersections with boxes. The oracle supplies these tests.
Let \(c\) be the center found by this construction and
\(B=P[c]=(P-c)\cap(c-P)\).
As in \Cref{app:center-grid}, apply \Cref{eq:sparsify} to
\((r/8)\Z^d\) in \(B\), where \(r\) is the radius of the inner box.
The resulting lattice \(\Gamma\) satisfies
\(\Gamma+B/4=\R^d\) and \(G(P,\Gamma)=2^{O(d)}\).
Use \Cref{ext:dk} to enumerate \(P\cap\Gamma\), testing membership
with the oracle. Let \(Q=\conv(P\cap\Gamma)\) and
\(Q_s=c+s(Q-c)\). We claim that
\[
 Q_{1/2}\subseteq Q\subseteq P\subseteq Q_2 .
\]
Indeed, fix \(x\in P\) and a linear function \(f\). Choose \(b\in B\)
maximizing \(f\) on \(B\). By convexity,
\[
 \frac{x+c}{2}+\frac b4+\frac B4\subseteq P .
\]
This translate of \(B/4\) contains a point \(y\in\Gamma\).
By symmetry of \(B\), we have \(f(y)\ge f((x+c)/2)\).
Since this holds for every \(f\), the separating hyperplane theorem implies
\((x+c)/2\in Q\). In particular \(c\in Q\), proving the inclusions.
We can describe both polytopes by linear programs of size
\(2^{O(n)}\poly(L)\) using variables for the coefficients in
convex combinations of the enumerated points.

\paragraph{Choosing \(Y\) and listing the integer points in \(YQ_2\).}
Apply \Cref{lem:first-projection} to \(Q_{1/2}\). If it certifies
feasibility, then \(P\) contains an integer point. Otherwise let
\(Y\) and \(z\) be the matrix and center it returns, and let
\(r=\rank Y\). We enumerate \(\mathcal Z=YQ_2\cap\Z^r\).
To see why the list is still short, observe that \(YQ_2\) is a
translate of \(4YQ_{1/2}\). In any translate of \(YQ_2\), group
the integer points by their residues modulo four. Subtracting the
residue and dividing by four maps each group to integer points in
a translate of \(YQ_{1/2}\). By \Cref{app:label-count},
\[
 G(YQ_2,\Z^r)\le4^r G(YQ_{1/2},\Z^r)=2^{O(d)} .
\]

Since \(P\subseteq Q_2\), the list includes \(Yx\) for every
feasible integer point \(x\). As in \Cref{sec:group-branches},
we discard a point \(z'\) if the image of \(e\) is zero after
imposing \(Yx=z'\). If no points remain, we report infeasibility.
Otherwise we choose \(V\) as in \Cref{sec:group-branches}. If \(V=0\),
\Cref{thm:combined} implies that every translate
of \(YQ_2/3\) meets \(\Z^r\). Hence some \(a\in(Q_2+2z)/3\) satisfies
\(Ya\in\Z^r\). By \Cref{eq:first-kernel-cover}, we can move
within its fiber to an integer point in
\[
 a+\tfrac23 Q_{1/2}[z]\subseteq
 \tfrac13 Q_2+\tfrac23 Q_{1/2}=Q\subseteq P .
\]
The equality follows from convexity and \(\tfrac13\cdot2+\tfrac23\cdot\tfrac12=1\).

\paragraph{Recursion and running time.}
If \(V\ne0\), we branch on the values of \(VYx\) as in \eqref{eq:child-flat}
and return to the original set \(C\) on each branch. We preprocess
the branch before passing the state to the child. Even with the
larger set of integer points in \(YQ_2\), the score at the inherited prices is at most
the parent's budget, since the argument from \Cref{eq:label-quotient}
to \Cref{eq:second-budget} uses only the relations imposed separately
at each \(z'\). On a smaller affine space we can discard linearly dependent functions,
preserving \Cref{eq:raw-cutoff}.
Thus \Cref{thm:tree} still bounds the number of nodes.

It remains to bound the bit lengths in terms of the original input.
In the original coordinates, the basis vectors \(b_i\) have length
at most \(2\sqrt n R\). At each restriction to an affine subspace,
Dadush's algorithm finds the lattice point in that subspace closest
to the center of the restricted ball. If this point lies outside
the ball, the algorithm reports infeasibility. Thus the point \(p\)
returned in the original coordinates lies in \(R B_2^n\)
\cite[proof of Lemma~7.2.1]{DadushThesis}. Bounds on the minors
of the basis matrix therefore show that the coordinate maps and
their inverses on the restricted affine subspaces have bit length
\(\poly(L)\). The argument in Appendix~\ref{app:charts}
still applies before preprocessing the next branch. Each point of \(\mathcal Z\) has
a real lift in \(Q_2\subseteq 2P-c\), and the correction to an
integral lift lies in \(\tfrac23 Q_{1/2}[z]\). Both have bounded
norm in the original coordinates, and the vectors spanning
\(\ker Y\) lie in \(2Q_{1/2}[z]\). Thus the equations of the branch
have polynomial bit length. By \Cref{thm:reset}, the state at each
node uses \(2^{O(n)}\poly(L)\) bits. As in \Cref{sec:implementation},
the work per node and the total running time are \(2^{O(n)}\poly(L)\).

To recover a point, bisect \([-R,R]^n\) one coordinate at a time.
At each step, run the decision algorithm on the intersection of
\(C\) with one half of the current box and keep a feasible half.
To separate a point from this intersection, first check the box
constraints. If the point satisfies them, query the separation
oracle for \(C\). After \(O(n\log(2R))\) tests the box contains
a single integer point.
\end{proof}

\small
\paragraph{Acknowledgements.}
The author would like to thank Aleksandr Kazachkov and Alexandre Jacquillat
for graciously teaching him the basics of integer programming.

\paragraph{Statement on AI use.}
The main results of this paper were discovered by ChatGPT 6.3 Astra
after a long series of conversations with ChatGPT 6 Astra and 6.2 Astra.
OpenAI Codex was also used to search the literature and to draft and
revise the manuscript. The author takes full responsibility for this
paper and its contents.

\setlength{\bibsep}{3pt}

\end{document}